\documentclass[pre,showpacs,preprintnumbers,amsmath,amssymb]{revtex4-1}
\usepackage{graphicx}
\usepackage{bm}
\usepackage{color}
\usepackage{xcolor}
\usepackage{amssymb}
\usepackage{epsfig}
\DeclareGraphicsExtensions{.png,.pdf}

\begin{document}

\title{Generalized Wishart processes: a complexity parameter formulation  }
\author{Pragya Shukla}
\affiliation{ Department of Physics, Indian Institute of Technology, Kharagpur-721302, West Bengal, India \\\\
E-Mail: shukla@phy.iitkgp.ac.in}
\date{\today}

\widetext

\begin{abstract}

We theoretically analyze generalized Wishart processes  where a  multivariate Gaussian ensemble of positive semi-definite random matrices evolves with varying ensemble parameters, passing through many intermediate non-equilibrium stages,  to a standard Wishart equilibrium. An important aspect of our analysis is 
the  complexity parameter technique that helps  to reduce the multiparametric dynamics  to a single parameter and enables thereby to address a diverse range of these processes by a common mathematical formulation. 
The latter not only helps to identify underlying universality classes among the generalized Wishart processes, it also facilitates analysis of sparse Wishart ensembles for which very few theoretical results are available.

\end{abstract}

\maketitle

\section{Introduction}

Wishart matrices, encoding  correlations among multiple variables in high dimensions,  appear as important analytical tools in a wide range of  areas of fundamental  as well as current industrial interest 
\cite{wil62, joh01,  baik05, paul07, nad08, joh07, yao15, fuk90,  fyo97,  alt00, hol00, ver94a, pat06, nov08, bur04, pre88,  amb94, ake97, joh00, kat03, sch08, nad09, nad10}.
While previous studies have been usually confined to standard Wishart matrices \cite{wis1, ake11} and their deformations \cite{ake08, vin1, vin2, vin3, ag, ack, sp, pslg},  their increasing applications necessitate a consideration of their multivariate generalizations and is primary focus of the current theoretical analysis. Some important applications in this context are reduced density matrices in quantum information \cite{page, zyc01, psds1, satya1}, feature covariance matrix  in deep neural networks \cite{penn17a, penn17b, penn17c}, gram matrices in kernel analysis \cite{jac18, fan20, sag17, adv20},  sample correlations matrices in high-dimensional statistical data analysis where classical statistics fails \cite{karoui}, signal processing in wireless communications \cite{tel99, tul04, dig04}, and asset returns in finance and atmospheric physics \cite{lal99, ple99, bou11}.

 A standard Wishart matrix represents an ensemble of symmetric, positive-definite  matrices,   constructed from independent and identically distributed Gaussian vectors and therefore essentially free of  parameters. A generalized Wishart matrix, a multiparametric version of the standard Wishart matrix, typically relaxes  these assumptions to model more complex data structures, such as non-normal, dependent, or time-varying data with underlying correlations in high dimensions. Indeed, for a meaningful potential modelling, as intuitively expected, the parameters of the matrix ensemble must be representative of the system under consideration. The validity of the ensemble chosen thus depends on the extent the information about the system can be mimicked through the ensemble parameters. The choice of the basis used for the matrix representation also plays a significant role; a physically motivated choice is the basis that preserves the underlying symmetry conditions.   As a complex system can in general be sensitive to many system conditions, which may also differ from one basis state to the another,  an appropriate  ensemble is expected to be multiparametric. This motivates us to theoretically analyze the ensemble averaged spectral density for a multi-parametric  Wishart ensembles.

The dependence on multiple parameters often makes the statistical analysis of the realistically applicable ensemble a technically difficult task. Further complications often arise due to dynamical aspects of the systems where these matrices appear. As the system parameters are expected to vary under any useful application e.g. neural network dynamics, the data set correlations and related ensemble parameters also vary, thereby  making it necessary to study the dynamics of the associated matrix ensemble.  Indeed, in addition to their behaviour under a given set of system conditions, the dynamics of the matrix and thereby its spectrum is  an important source of information and an active area of current investigation.  For example, the evolution from the separability to maximum entanglement  of a bipartite pure state  requires an analysis of the evolution of the reduced density matrix spectrum with changing system conditions. The training in deep neural networks reshapes the covariance matrix of the post activations at each layer. The variation in the data structure  e.g. in feature space due to neural network learning process manifest through the ensemble density dynamics in matrix space, with new correlations introduced among them, as well as in the ensemble parameters space. As the data passes through layers, noise or irrelevant directions are suppressed, large eigenvalues corresponding to meaningful data patterns grow, new nonlinear combinations appear and the spectrum gradually becomes more structured. This spectral reorganisation gradually converts random features into structured representations that capture the underlying structure of the data. Indeed the eigenvectors of the covariance matrix at the outermost layer represent  the features  learned  by the network and the eigenvalues as the importance of those features. Such dynamics is also an important tool for  financial econometrics (as an alternative to multivariate GARCH models).

A stochastic process where the wishart matrix evolves over a pseudo time like variable,  giving rise to various intermediate ensembles of generalized wishart matrices is referred as generalized Wishart process (GWP). Previous studies \cite{pslg, sp}, analyzed the dynamics of eigenvalues and eigenfunctions associated with  standard Wishart process i.e evolution of Wishart matrices due to random perturbation of one standard wishart matrix by another  with perturbation strength as the evolution parameter. In this work, we analyze the generalized Wishart process due to multiparametric variations and derive the theoretical formulation for the evolution equation of their spectral statistics and its solution for various initial conditions. The route for our theoretical analysis is based on the complexity parameter formulation, previously derived for generalized Gaussian Hermitian processes that describes the dynamics of a system represented by a multivariate Gaussian ensemble of Hermitian matrices in a multidimensional ensemble parameter space \cite{pijmp}. The formulation is based on transforming the  original ensemble parameter space to another, referred later as the complexity space.  Thus the system is represented by a new ensemble after the transformation that undergoes a single parameter evolution along a specific path fixed by complexity constants. 
As the transformation does not affect the matrix structure but only the parameters of the ensemble, it leaves the stochastic dynamics in the associated matrix space unaffected by the mapping.  An additional advantage of the transformation is that the evolution equation of the ensemble density reduces to a well-studied form, namely, Dyson's Brownian motion model. As the latter model has been previously analyzed in great detail, existing results can directly be used to gain new insights in generalized wishart processes . But as revealed by current study,   in contrast to  complexity parameter approach for generalized  Hermitian processes  where it is exact, its Wishart matrix generalization    is   technically more complicated and requires approximations. Indeed, although the matrix appearing in a generalized Wishart process is  Hermitian too, it  is a product of two rectangular matrices, is semi positive definite and thereby subjected to additional constraints, rendering previous formulation thus inapplicable. This motivates us to pursue the complexity parameter formulation for generalized Wishart processes and thereby gain insights in related spectral statistics dynamics, an information  required in many domains of current interest.

As indicated by previous studies, underlying complicated correlations manifest through statistical behavior of their eigenvalues and eigenfunctions, rendering the latter as an important source of information for the former. Indeed a wide range of physical properties of complex systems can  theoretically be formulated in terms of the eigenvalues and eigenfunctions of Wishart matrices. For example, the eigenvectors and eigenvalues of the data covariance matrix play an  important role in  principal component analysis (PCA), the main linear technique for dimensionality reduction (the transformation of data from a high-dimensional space to a low-dimensional one so that the low-gdimensional representation retains relevant properties of the original data) \cite{wil62, joh01, baik05, nad08, joh07, yao15}.  Based on PCA, the first few eigenvectors can often be interpreted as those governing  the large-scale physical behavior of the system. The eigenvalues of the reduced density matrix,  a Wishart matrix,  form the entanglement spectrum, leading to various entanglement entropies measuring how far the system deviates from separability \cite{psds1}.  In deep neural networks, the eigenvectors of the data covariance matrix form principal directions of information in feature learning with the network often aligning with top eigenmodes \cite{penn17a, penn17b, penn17c, jac18, fan20, sag17, adv20}. The eigenvalues also control the test error behavior as well as emergence of phase transitions in the network.   In finance and real world data analysis or signal processing, the empirical covariance matrices are often noisy \cite{lal99, ple99, bou11}. The statistical behavior of the bulk of their spectrum however approaches universal behaviour if the matrix elements are of the same order of magnitude e.g. described by identical and independent distributions. This gives a baseline for noise, with those lying outside representing a true corrrelation and is often used as a foundation to separate dominant correlation from noise. In quantitative finance, the universal aspects help to identify genuine factors governing the stock market dynamics and thereby improve portfolio optimization.   The  current work is motivated by the relevance of spectral analysis of these matrices in various domains of complex systems, some of them  mentioned above.

 The paper is organized as follows. Section II discusses the preliminaries and also defines the  ensemble density of the rectangular matrices $C$ (real or complex) that lead to a multiparametric Wishart matrix ensemble; here we consider both uncorrelated as well as correlated ensembles. Section III briefly reviews the complexity parameter formulation for the  $C$-matrix ensemble that has been discussed in detail in \cite{psds1}.  As the detailed formulation is technically rigorous, its presentation requires large space and has been discussed in a series of papers for the ensembles with Hermitian and non Hermitian constraints, here we avoid repetition and include only those aspect of the formulation which are relevant for the current analysis. Section IV discusses the derivation of the stochastic equation  for the generalized Wishart processes and thereby the dynamics of the spectral JPDF. The latter equation is used in section V to derive the evolution equation for the spectral density and its solution by the standard resolvent approach for many initial conditions. Section VI presents the derivation of the probability density for the largest and smallest eigenvalues of the generalized Wishart matrix.  We conclude in section VII with a summary of our main results and open questions for future studies. To avoid distraction from our main results, many details of our theoretical formulation are moved to supplementary material \cite{sup}.
 
 \section{Preliminaries}

\subsection{Matrix Behavior} Generalizing the notion of variance to multiple dimensions,  a Wishart matrix  basically is a square matrix giving the covariance between each pair of the elements of a given random vector or many vector pairs with real or complex entries. Consider a rectangular matrix, say $C$, of dimension $(N+\nu) \times N$, the sample covariance matrix associated with $C$ can be defined as a $N \times N$ matrix $S=C^{\dagger} C$ or $(N+\nu)  \times (N+\nu) $ matrix  $W= C. C^{\dagger}$ 

The singular value decomposition of  $C$ can be given as $C= U^{\dagger} {\Lambda} V$ with $\Lambda$ as a $(N+\nu) \times N$ rectangular diagonal matrix with $N$ singular values of $C$, referred here as $\lambda_j$, appearing along the diagonal of upper $N \times N$ block supplemented by lower block consisting of $\nu$ rows with entries as zero. Here $U$ and $V$ are the unitary matrices, of size  $(N+\nu) \times (N+\nu)$ and $N \times N$, respectively : $U \cdot U^{\dagger} =I$ and $V^{\dagger} \cdot V =I$ with $I$ as an identity matrix. 

Both  $S$ and $W$ are Hermitian matrices with real eigenvalues but subjected to semi positive-definite constraint.  The eigenvalues equation for the matrix $S$  can be given as $S = V^{\dagger} \; E_s \; V$ with $E_s =\left[x_n \delta_{mn} \right]$  as the $N \times N$ diagonal matrix, with its diagonal entries $x_n$  related to singular values of $C$: $E_s = \Lambda^{\dagger} \cdot \Lambda$. The columns of the $N \times N$  eigenvector matrix $V$ consist of the eigenvectors $V_n$,  for $n=1. \ldots, N$,  (with $V_{kn}$ denoting the $k^{th}$ component of an eigenvector $V_n$ with corresponding eigenvalue $x_n$).

The eigenvalues equation for the matrix $W$  can similarly be given as $W= U^{\dagger} \; E_w  \;  U$ with $E_w$  as the $(N+\nu) \times (N+\nu)$ diagonal matrix with square of singular values of $C$  as its diagonal entries: $E_w= \Lambda \cdot \Lambda^{\dagger}$  and $U$ as its $(N+\nu) \times (N+\nu)$  eigenvector matrix. 
As clear from the above, the matrices $S$ and $W$ are Hermitian matrices, sharing the same set of $N$ non-zero eigenvalues $x_k$, $k=1 \to N$. In addition, $W$ has $\nu$ eigenvalues that are exactly zero.

\subsection {Ensemble Behavior} 

The ensemble density  of both matrices $S$ and $W$   can in principal be derived from that of matrix $C$. 
 Referring the ensemble density of $C$  as $\rho(C)$, we have 
 \begin{eqnarray}
 \rho_s(S) &=& \int \delta(S- C^{\dagger}. C) \; \rho(C) \; {\rm D}\Omega_c,  \label{def1}  \\
 \rho_w(W) &=& \int \delta(W- C. C^{\dagger}) \; \rho(C) \; {\rm D}\Omega_c.   \label{def2}
 \end{eqnarray}
 with ${\rm D}\Omega_c$ as the differential volume measure of the $C$-matrix space: ${\rm D}\Omega_c \equiv \prod_{k,l} dC_{kl}$. As clear from the above relations,  the type and strength of randomization of the matrix elements of $C$ can lead to many different types of generalized Wishart ensembles. For example, elliptical Wishart ensmbles are formulated by replacing the assumption of a multivariate normal distribution with a broader class of elliptical distributions (like the multivariate t-distribution). This allows for heavier or lighter tails and captures outliers better than pure Gaussian models. Another previously studied type is that of singular Wishart Matrices, often encountered when the number of observations $N_o$ is less than the number of dimensions $N_d$, resulting in a singular random matrix. For clarity of presentation of our ideas, here we consider cases only with gaussian randomness which can give rise to following two main types:

{(i) \it Standard Wishart ensemble:} In this case,  the elements of $C$-matrix are described by a i.i.d Gaussian distributions ${\rho}(C) \propto {\rm exp}\left[- {1\over 2}  \sum_{k,l} |C_{kl}|^2 \right] $. The latter on substitution in eq.(\ref{def1}) and eq.(\ref{def2}) leads to the standard Wishart ensemble density for $\rho_s(S)$ and $\rho_w(W)$.

{(ii) \it Generalized Wishart Ensemble:} In this case, the matrix elements of $C$ are described by a multivariate Gaussian distribution i.e ${\rho}(C; v,b) = {\rm exp}\left[- {\mathcal C}^T \cdot \Sigma^{-1} \cdot \mathcal C \right]$ with ${\mathcal C}$ as a column vector consisting of matrix elements of $C$: ${\mathcal C}_{\mu} = C_{kl}$ with $\mu=1 \to N^2$ and $\Sigma$ as the covariance matrix.  The ensembles representing the matrices $S$ and $W$ now belong to generalized Wishart matrix ensembles.

\subsection{Spectral Statistics}

Following from eqs.(\ref{def1}, \ref{def2}),  the  matrix elements  of  $S$ and $W$ are randomly distributed. This in turn randomizes their eigenvalues and eigenfunctions thus rendering it imperative to consider their distributions.  Confining present analysis  to eigenvalues only,  the joint probability density function ({\it jpdf} ) $ P_x(x_1,  \ldots x_N)$, for the eigenvalues  $x_n $  of $S$ and $W$  can be defined as 
\begin{eqnarray}
 P_x(x_1,  \ldots x_N) = \int   \prod_{n=1}^N \delta(x_n- x_{n}[S])  \;  \rho_s(S) \; {\rm D}S.
\label{pe}
\end{eqnarray}
with ${\rm D}S \equiv \prod_{kl}  {\rm d} S_{kl}$.

In principle, all  spectral statistics measures  of the ensemble $\rho_s(S)$ and $\rho_w(W)$ can  be derived from $ P_x(x_1,  \ldots x_N)$ (for brevity also written as $P_x(X)$ with $X \equiv \{x_1, x_2, \ldots, x_N \}$).  As the measures describe the local fluctuations of the spectral density $\rho_x(x)$ at a  point $x$ on the real spectral line, this makes  $\rho_x(x)$ as the most relevant basic tool  for the statistical analysis.  Defined as $\rho_x(x)  = \sum_{k=1}^N \delta(x-x_k)$, its average  over an  ensemble  at  an arbitrary spectral point $x$  can  be expressed as    
\begin{eqnarray}
 R_{1}(x) = N \, \langle \rho_x(x) \rangle ={ N! \over {(N-1)!}}\int \delta(x-x_1) P_x (X) \, {\rm  D}\Omega
\label{rr0}
\end{eqnarray}
where  ${\rm D} \Omega \equiv  \prod_{n=1}^N \;{\rm d}x_{n} $ and $\langle . \rangle$ as the ensemble average. The prefactor $N$  in the above definition follows from the normalization condition $\int {\rm d}x \, R_{1}(x) = N$, equivalently, $\int P_x(X; \tau) \, {\rm  D}\Omega =1$.

 Extreme eigenvalues—the largest and smallest values in a matrix's spectrum—measure the maximum and minimum stretching or energy of a linear system. They control system stability, bound error rates in the data processing and define fundamental physical and structural limits. This renders the extreme eigenvalue  statistics an  important measure relevant in many domains where Wishart matrices appear.

Assuming that the upper bound on the eigenvalues is $y$ i.e no eigenvalue lies beyond $y$, equivalently $x_1, x_2, x_3 \ldots x_N \le y$, the corresponding probability $P_{max}(x_{max} \le y)$ can be derived from $P_x$ as  
 \begin{eqnarray}
P_{max}(x_{max} \le y) &=& \int_{0}^y {\rm d}x_1 \ldots  \int_{0}^y {\rm d}x_N  \; 
P_x(x_1, \ldots, x_N) \\
&=&  \int_{0}^{\infty} {\rm d}x_1 \ldots  \int_{0}^{\infty} {\rm d}x_N  \;  f(y) \; P_x 
\label{ex1}
\end{eqnarray}
where $P_x \equiv P_x(x_1, \ldots, x_N)$ and the function $f$ imposes the constraint that no eigenvalue exceeds $t$:  $f(y)= \prod_{k=1}^N f_k$ with $f_k = \Theta(y-x_k)$ and $ \Theta(y-x_k)$ as the step function: $ \Theta(y-x_k) =1$ for $y >x_k$ and $0$ for $y < x_k$. 

The probability $P_{min}(x_{min} \ge y)$ that the lower bound on the eigenvalues is $y$ i.e no eigenvalue lies below $y$, equivalently $x_1, x_2, x_3 \ldots x_N \ge y$, can similarly be given as  

 \begin{eqnarray}
P_{min}(x_{min} \ge y) &=& \int_{s}^{\infty} {\rm d}x_1 \ldots  \int_{s}^{\infty} {\rm d}x_N  \; 
P_x(x_1, \ldots, x_N) \\
&=&  \int_{0}^{\infty} {\rm d}x_1 \ldots  \int_{0}^{\infty} {\rm d}x_N  \;  g(y) \; P_x 
\label{ex1m}
\end{eqnarray}
with the function $g(y)$ imposing the lower bound that no eigenvalue is below $y$:  $g(y)= \prod_{k=1}^N g_k$ with $g_k = \Theta(x_k-y)$.

In addition to an extreme eigenvalue distribution, important insights can also be gained by the ordered distribution  of the eigenvalues. For example, an important measure to detect significant components in principal component analysis (PCA), is the ratio $r_i = \frac{x_i}{\sum_{j=1}^{N} x_j}$, with $x_i$ as the $i^{\text{th}}$ ordered eigenvalue and $N$ as the total number of eigenvalues. In case of an ensemble, the ratio $r_i$ averaged over whole ensemble: $\langle r_i \rangle = \int r_i \; P_{ord} $ where $P_{ord}$ is the {\it jpdf} of ordered eigenvalues (with "ord" implying ordered distribution); it  measures the contribution of the $x_i$ to the total variance, identifying the dominating modes among the ensembles.  For cases, where $\sum_{j=1}^{N} x_j$ is constant, $\langle r_i \rangle = \int x_i \; P_{ord}$.

With both $S$ and $W$ as positive semi-definite matrices, the distribution  $P_x(x_1,  \ldots x_N)$  describes the probability density of the eigenvalues $0 \le x_1, x_2, \ldots, x_N \le \infty$ (lying along the real line and not subjected  to any constraint on their order).  Assuming the eigenvalues ordered as  $x_1 < x_2 < x_3 \ldots < x_N$, their probability density $P_{ord}$ can be given as 

\begin{eqnarray}
P_{ord}(x_1, x_2, \ldots, x_N)  =  C_o \, P_x(x_1, x_2, \ldots, x_N) \; \prod_{n=1}^{N-1}  \Theta(x_{n+1}-x_{n})
\label{exp1}
\end{eqnarray}
with  $\Theta(x_{n+1}-x_{n})=1$ for $x_{n+1} \ge x_{n}$ and $0$ for  $x_{n+1} < x_{n}$ and 
 $C_o$ as  the normalization factor. Assuming $P_x$ as permutation symmetric, we have $C_o={N}!$. If the variables are statistically distinguishable or the joint density is not symmetric, $C_o$ is then determined by integrating over the ordered sector.

\section{{Mapping of Generalized Wishart processes to standard  Wishart processes}}

A matrix ensemble representing a linear operator of a physical system depends on three types of parameters: namely, the system parameters, the basis parameters and the ensemble parameters. While the first  type depend on the underlying system conditions, both dynamic as well static, the second and the third type depend on the choice of the basis and the ensemble. In principle, a linear operator can be represented in any arbitrary basis and modelled by an arbitrary ensemble. For analysis of physical properties, however, it is useful to choose a basis that preserve the invariant system conditions e.g. symmetries, conservation laws (referred as the physically motivated basis); the latter appear as the matrix constraints in such a basis. Additionally, an appropriate choice of the ensemble is the one that reflects the changes in system conditions through its parameters. This requires the ensemble parameters as  the functions of both system parameters as well as basis parameters. Thus,  based on available information and system conditions, a system can be represented by different ensembles (in nature e.g. Gaussian or non-Gaussian and/or ensemble parameters). We confine the  present study to the systems condition for which the $C$-matrix can be well represented by a Gaussian ensemble.

Assuming that $\rho(C)$ in eqs.(\ref{def1}, \ref{def2}) describes a multivariate Gaussian ensemble, our primary objective is to derive the ensemble averaged spectral statistics of the $S$ and $W$ ensembles appearing at an arbitrary state of generalized Wishart process in the complexity space.  From definition in eq.(\ref{def1}, \ref{def2}), this  in turn requires a prior information about the diffusion process of $\rho(C)$ in the complexity space. The latter process was studied in great detail in \cite{psds1}  in context of Von-Neumann entropy of the reduced density matrix $C C^{\dagger}$, subject to unit trace condition.  As the diffusion process for the spectral {\it jpdf}  of  $C^{\dagger} C$  in the present study is  analogous as  in \cite{psds1}, we avoid repetition and  discuss it here only briefly to keep the paper  self contained. It is worth emphasizing however that the subsequent analysis in the current work, in addition to its primary focus, is completely different. For example,  in contrast to unit trace Wishart process studied in \cite{psds1} with emphasis on entanglement measures, the current work  analyzes the spectral statistics of $C^{\dagger} C$  without unit trace condition. Additionally,  here  we consider both cases of $C$, one with independent matrix elements and another with pairwise correlated ones.

\subsection{Complexity space evolution of Independent  $C$-matrix ensemble}

 We first consider a real rectangular matrix $C$ with its elements distributed independently  with arbitrary mean values  and variances: $\langle{C_{kl}}\rangle = b_{kl}$ and  $\langle{C_{kl}^2 }\rangle - \langle{C_{kl}}\rangle^2  = v_{kl}$ for $k=1 \to (N+\nu), l=1 \to N$.   Invoking maximum entropy hypothesis, the ensemble density of $C$ can then be described by a multivariate Gaussian distribution 
 \begin{eqnarray}
{\rho}(C; v,b)    &=&  \mathcal{N} \;  {\rm exp}\left[-  \sum_{k,l} \;{1\over 2 v_{kl}} \left( C_{kl} -b_{kl} \right)^2 \right] 
\label{rhoz}
\end{eqnarray}
with $\sum_{k,l}  \equiv \sum_{k=1}^N (N+\nu) \sum_{l=1}^{N} $ and the normalization constant $\mathcal{N} = \prod_{k,l, s} (2 \pi v_{kl})^{-1/2} $.  Here $v \equiv \left[v_{kl} \right]$ and $b\equiv \left[b_{kl} \right]$ refer to $M=(N+\nu) N$-dimensional matrices of variances and mean values of $C_{kl}$. Clearly, with different choices of $v$ and $b$-matrices with some of them  approaching  zero values too, eq.(\ref{rhoz}) can give rise to varied ensembles of  the matrices $C$, consisting of both random as well as non-random matrix elements.

 A small perturbation of $C$ due to changing system conditions  causes its matrix elements  undergo a dynamics, thereby  leading to an evolution of $\rho$ in the matrix space.  
 A change of entries $C_{kl}$ of a given matrix in the ensemble  however also affects  the ensemble parameters e.g. the moments $\langle (C_{kl})^n \rangle$ causing an evolution of  $\rho$  in the ensemble parameter space due to change in the parameters $v_{kl} \rightarrow v_{kl}+\delta v_{kl}$ and $b_{kl} \rightarrow b_{kl}+\delta b_{kl}$  over time $t$. Further as the state may have memory of its past, each $v_{kl}$ and $b_{kl}$ can be a function of many time-histories. 
 
 We  consider a particular flow of $ \rho(C)$ in the $C$-matrix space generated by an operator $L=\sum_{k,l} \frac{\partial}{\partial C_{kl}}\left[ \frac{\partial  }{\partial C_{kl}}+\gamma \; C_{kl} \; \right]$ (describing the diffusion of the matrix elements with a constant drift and confined by a quadratic potential). Here $\gamma$ is an arbitrary parameter,  (i.e giving the variance of  matrix elements at the end of the evolution) and can usually be set to $1$. A choice of $\gamma=0$ however can give rise to an evolution without an equilibrium end-point.  As discussed in \cite{psds1} (also included in {\it supplementary material}  \cite{sup}), the matrix space stochastic dynamics of $ \rho(C)$ generated by $L$ can be shown to be exactly analogous to a generalized process generated  by a multi-parametric generator $T\equiv \sum_{k\le l}\left[(1-\gamma v_{kl}) \; {\partial \over\partial v_{kl}} - \gamma b_{kl} {\partial \over\partial b_{kl}}\right]$: $ T \rho = L \rho$.
A transformation of the $\{v,b\}$ space to  another space described by parameters $t \equiv \{t_1, \ldots, t_M \}$ and known as the "complexity space" further reduces the evolution to a single parametric evolution, namely $t_1$.  With $t_2, \ldots, t_M$ as the constants of motion, the path of evolution in the $t$-space is subjected to a set of conditions determined from the global constraints on the system e.g. the symmetries and conservation laws (invariant ones under perturbation). Alternatively stated, the path of evolution  is characterized by the underlying symmetries and conservation laws of the system.
As it is in general possible to choose a symmetry preserving  basis to represent the system, $t_2, \ldots, t_M$ can be expressed in terms of the basis constants and will hereafter be referred as "complexity space constants" or "complexity constants" for brevity.

Based on complexity parameter formulation discussed in detail in \cite{psds1} and also in \cite{sup}, the multi-parametric evolution of $ \rho_c(C)$ in $\{v_{kl}, b_{kl}\}$ parameter space can be described by a single parameter evolution in complexity parameter space,

\begin{eqnarray}
\frac{\partial \rho}{\partial \tau} =  \sum_{k,l} \frac{\partial}{\partial C_{kl}}\left[ \frac{\partial  \rho}{\partial C_{kl}}+\gamma \; C_{kl} \; \rho \right]
\label{ch8}
\end{eqnarray}
The evolution parameter  $\tau = \tau(\{v_{kl}, b_{kl}\}$ is a functional of system parameters: it is a function  of all the distribution parameters which in turn are the  functions of system parameters and the latter  in turn are functions of time. As it contains information about the complexity of the ensemble,   $\tau$ is known as the ensemble complexity parameter,
\begin{eqnarray}
\tau=-\frac{1}{\gamma} \; \sum_{k,l} \left[ q_{kl;1} \, {\rm ln}  |(1- 2 \gamma v_{kl})  | + q_{kl;2} \, {\rm ln}  |b_{kl}|^2\right]+ c_0
\label{y}
\end{eqnarray}
with $q_{kl;s}$, with $s=1,2$ as arbitrary constants subjected to condition $\sum_{k,l=1}^M  q_{kl; s}= 1$ and  their values depend on the characteristic surface in $\{v,b \}$ space over which the evolution takes place.  Alternatively stated, their values depend on whether $v_{kl}, b_{kl}$ undergoing variation due to changing system conditions or remain invariant. 
For example, for the case in  which all $v_{kl}$ remain non-zero but all $b_{kl}=0$ throughout the evolution,  it is appropriate to choose $q_{kl;1}=1/N(N+\nu)$ and $q_{kl;2}=0$ (for all $k,l$). The choice fulfils the condition $\sum_{k,l=1}^{N, (N+\nu)}  q_{kl; 1}= 1$.  

The integration constant in eq.(\ref{y}) is determined by the $\tau$-value, say $\tau_0$, for the  initial state of the ensemble. Assuming that the latter is  characterized by the parameters $v_{kl;0}, b_{kl;0}$, and, denoting corresponding $\tau$  as $\tau_0$, we then have 
\begin{equation}
\tau-\tau_0 = \frac{2}{M}
\left[\sum_{k,l} p_{kl} \ln \frac{|1-2\gamma v_{kl;0}|}{|1-2\gamma v_{kl}|} +2 \sum_{k,l} q_{kl} \ln \frac{|b_{kl;0}|}{|b_{kl}|}
\right]
\label{y1}
\end{equation}
As clear from the above, $\tau-\tau_0$ involves only evolving $v_{kl}, b_{kl}$, those remaining constant are cancelled by the $\tau_0$. Further, for  $v_{kl} \to 1/2 \gamma$ or $b_{kl} \to 0$, during the evolution, the above equation has a logarithmic singularity but the latter can be avoided by choosing the correct charateristic solution (e.g by setting $p_{kl;1}=0$ or $q_{kl}=0$ respectively).

Eq.(\ref{ch8}) describes a $\tau$-governed diffusion process in $C$-matrix space, starting from an arbitrary initial ensemble density (say $\rho_0(C,\tau_0)$ at $\tau_0=\tau(v_0, b_0)$ with $v_0, b_0$ as the initial ensemble parameters) and subject to a finite drift.   The evolution  reaches a steady state when ${\partial \rho/\partial \tau}\rightarrow 0$ with $\rho$ approaching the probability density of the stationary Wishart ensemble, $\rho \propto {\rm e}^{-(\gamma/2) {\rm Tr}C^2}$.

 As mentioned below eq.(\ref{rhoz}),  a wide range of systems, with different $\{v, b \}$ set can be represented by the ensemble density given by eq.(\ref{rhoz}) and eq.(\ref{ch8}) describes their evolution with varying system parametric conditions from some arbitrary initial condition.  But with system information in eq.(\ref{ch8})  appering only through $\tau$, its solution $\rho(C; \tau)$  does not register   the details of the $v$ and $b$ matrices and remains same for different ensembles if they have same $\tau$-value and  share same set of global constraints \cite{psds1}. The latter appear through the constants of evolution $t_2, \ldots, t_M$   that characterize the path of the evolution in the complexity space  \cite{psds1, sup}.

\subsection{Complexity space evolution of correlated $C$-matrix elements}

 For real matrices with  elements $C_{kl}$ as correlated  with arbitrary mean values  and variances, the ensemble density can be given as

\begin{eqnarray}
\rho(C) 
&=&  \mathcal{N}  \;  {\rm exp}\left[-  \sum_{i,j,k,l} B_{ijkl}\; C_{ij} C_{kl} - \sum_{k,l} A_{kl} C_{kl} \right]
\label{rhoco1}
\end{eqnarray}
with $A$ as a column vector of size $M=N(N+1)/2$, consisting of all  diagonals and upper off-diagonals elements $C_{kl}- \langle C_{kl}\rangle$ and $B=\Sigma^{-1}$ where $\Sigma$ is the covariance matrix of size $M \times M$: $\Sigma_{ijkl} = \langle C_{ij} C_{kl} \rangle - \langle C_{ij} \rangle \langle C_{kl} \rangle$. Here $A_{kl}= -2 \sum_{ij} B_{ijkl} \langle C_{ij}\rangle$. Alternatively, eq.(\ref{rhoco1}) can also be written as $\rho(C)  \propto  \exp\left[- {\mathcal C}^{T} \, B \, {\mathcal C}  \right]$ with ${\mathcal C}$ as a column vector consisting of all matrix elements of $C$.

Proceeding again as in previous case, the stochastic dynamics in the $C$-matrix space can again be described by eq.(\ref{ch8}). The parameter  $\tau = t_1(A, B) $ however now becomes (derived in {\it section II, supplementary material} \cite{sup}),
\begin{eqnarray}
\tau = \sum_{\mu, \nu} p_{\mu \nu} \int \frac{d B_{\mu \nu}}{ h_{\mu \nu}} +  \sum_{\mu} q_{\mu} \int \frac{d A_{\mu}}{f_{\mu}} + constant
\label{yc}
\end{eqnarray}
with $f_{\mu} = \gamma \, A_{\mu} - 4 \sum_{\nu} A_{\nu} B_{\nu \mu}$ and $h_{\mu \nu} =   2\gamma B_{\mu \nu} - 4 \sum_{\eta} B_{\mu \eta} B_{\nu \eta}$. Here $p_{\mu \nu}$, $q_{\mu}$ are arbitrary constants dependent on the initial conditions and as in previous case can be set to zero if the corresponding $A$ or $B$-parameter does not vary during the evolution. For some initial conditions,  $p_{\mu \nu}$ and $q_{\mu}$ can also be the functions of $A_{\mu}, B_{\mu \nu}$. A more general set of parameters $t_k$ is given in  {\it section II, supplementary material} \cite{sup}).

\subsection{ $C$ as a complex matrix}

Following similar steps, the results for sections A and B can be generalized to the ensembles of complex matrices with elements $C_{kl}=C_{kl;1} +C_{kl;2}$, taken from  the ensemble 
(i) ${\rho}(C; v,b)  = \mathcal{N} \;  {\rm exp}\left[-  \sum_{s=1}^{\beta}  \;{1\over 2 v_{kl;s}} \left( C_{kl;s} -b_{kl;s} \right)^2 \right]$ (uncorrelated case), and,
(ii) $\rho(C) = \mathcal{N}  \;  {\rm exp}\left[-  \sum_{s=1}^{\beta} \sum_{i,j,k,l} B_{ijkl;s}\; C_{ij;s} C_{kl;s} - \sum_{k,l;s} A_{kl;s} C_{kl;s} \right]$ for correlated case.  Here $\beta=2$ for $C$ as a complex matrix. Note for $\beta=1$, $\rho(C)$ reduces to the same forms as in eq.(\ref{rhoz}) and eq.(\ref{rhoco1}) (with $v_{kl;1} \equiv v_{kl}$ and $b_{kl;1} \equiv b_{kl}$). The stochastic dynamics in complex matrix space is again described by eq.(\ref{ch8}) and the multiparametric process can again be reduced to a single parameter process described by $\tau$. The latter  for the ensemble (i)  can be obtained from eq.(\ref{y}) by replacing 
$b_{kl} \to b_{kl;s}, v_{kl} \to  v_{kl;s}, p_{kl}  \to  p_{kl;s}, q_{kl}  \to  q_{kl;s}, \sum_{k,l} \to  \sum_{k,l;s} $. 
Similarly $\tau$  for the ensemble (ii)  is  given by eq.(\ref{yc}) by replacing $A_{\mu} \to A_{\mu; s}, B_{\mu \nu} \to  B_{\mu \nu;s}, p_{\mu \nu}  \to  p_{\mu \nu; s}, q_{\mu}  \to  q_{\mu;s}, h_{\mu \nu}  \to  h_{\mu \nu; s}, f_{\mu}  \to  f_{\mu;s},  \sum_{\mu, \nu} \to  \sum_{\mu, \nu; s} $.

\section{Spectral statistics  of generalized Wishart ensembles}

The $\tau$-governed diffusion in the $C$-matrix space can now be used to derive the evolution equation for the  joint probability density  function ({\it jpdf}) $P_x(x_1, x_2, \ldots,  x_N)$ of  the eigenvalues of $S$ (also for all non-zero eigenvalues of $W$); the equation is subsequently used  for our spectral statistics analysis in next section. The derivation involves two main steps in sequence: (i) determination of the moments of the $S$-matrix elements and thereby its eigenvalues, (ii) using Fokker-Planck formulation to determine the stochastic dynamics of $P_x$. As the derivation is discussed in detail in \cite{pslg, psds1} (also included in {\it supplementary material} to keep the paper self contained), below we describe the relevant steps only.

The Langevin equation corresponding to the Fokker-Planck equation (\ref{cdiff}) can be given as 
${{\rm d} C \over {\rm d}t} = -{\gamma \over 2} C(\tau) + V(\tau)$ or, equivalently,
\begin{eqnarray}
C(\tau+\delta \tau) =  
\approx   C(\tau) \; \left(1 -  \gamma \; \delta \tau \right) +  \sqrt{2 \; \delta \tau} \; V(\tau) + O((\delta \tau)^{3/2}).
\label{cdiff}
\end{eqnarray} 
where $V(\tau)$ can be interpreted as Gaussian matrix noise describe by the density $\rho_v({\mathcal V}) =\left(\frac{1}{2 \pi v^2}\right)^{\beta N (N+\nu)/2} {\rm e}^{-{1\over 2 \; v^2} \; {\rm Tr} ({\mathcal V} {\mathcal V}^{\dagger})}$. The first two moments of the $V$-matrix elements can be given as  $\langle{{\mathcal V}_{kl;s}(\tau)} \rangle = 0$, $\langle{ {\mathcal V}_{kl;s}(\tau) \;  {\mathcal V}_{mn;s'}(\tau')}\rangle=  \beta \; v^2 \; \delta_{km} \; \delta_{ln} \; \delta_{ss'}  \; \delta(\tau-\tau')$ \cite{pslg, psds1}. We note that the ensemble of matrices $V^{\dagger} V$ corresponds to the  stationary Wishart ensembles i.e Wishart orthogonal ensemble (WOE) for $\beta=1$ and Wishart unitary ensemble (WUE) for $\beta=2$.

Eq.(\ref{cdiff}) can now be used to determine the moments for  the matrix elements $S_{mn}= \sum_{k=1}^{N} C^*_{km} C_{kn}$ (see {\it supplementary material} \cite{sup}). 
The first moment can be given as $\langle{\delta S_{ mn}} \rangle =  2 \; (\beta \; v^2 \; (N+\nu) \; \delta_{mn} -  \gamma \; S_{mn}  )\; \delta \tau$. The second moment however depends on whether $S$ is real-symmetric  ($\beta=1$) or complex Hermitian ($\beta=2$):
$\langle\delta S_{mn} \; \delta S_{kl} \rangle  
= 2 \; v^2 \; (S_{mk}  \; \delta_{nl} + S_{ml}  \; \delta_{nk} + S_{nk} \; \delta_{ml} + S_{nl} \; \delta_{mk}) \; \delta \tau$
for $\beta=1$ and $\langle\delta S_{mn} \; \delta S_{kl}^* \rangle  
= 4 \; v^2 \; [S_{mk} \; \delta_{nl}  + S^*_{nl} \; \delta_{mk}] \; \delta \tau$ and 
$\langle\delta L_{mn} \; \delta L_{kl} \rangle  
= 4 \; v^2 \; [S_{ml}  \; \delta_{nk}  + S^*_{nk} \; \delta_{ml}] \; \delta \tau$ for $\beta=2$.

Based on the standard perturbation theory for Hermitian operators, a small change $\delta x_n$ in the eigenvalue $x_n$ of $S$ is   $\delta x_n = \delta S_{nn} +\sum_{m\not=n} {|\delta S_{mn}|^2 \over x_n-x_m}+
o((\delta S_{mn})^3)$; (here matrix $S+\delta S$ is represented in the eigenfunction basis of matrix $S$). 
 The above  gives, up to first order of $\delta \tau$ (see {\it supplementary matreial} \cite{sup}),   
$\langle{\delta x_n} \rangle= 2\beta v^2 \; \left[  (\nu+1) -  {\gamma\over \beta v^2} \; x_n +   \sum_{m=1,m\not=n}^{N} 
\; {{\bf 2} x_n \over x_n-x_m}\right] \delta \tau$ and 
$\langle{\delta x_n \delta x_m }\rangle = {\bf 8} \; v^2 \; x_n \; \delta_{nm} \; \delta \tau $. For simplification without loss of generality, hereafter we set $v^2=1/4$. Substitution of these moments in standard Fokker-Planck equation now gives

\begin{eqnarray}
 \frac{\partial P_{x}}{\partial \tau}= \sum_{n=1}^N \left[\frac{\partial^2 (x_n \; P_{x})}{\partial x_n^2} - \frac{\partial}{\partial x_n}\left( \sum_{m=1}^N \frac{\beta x_n}{x_n- x_m} + \beta \alpha - 2 \gamma x_n  \right)  P_{x}\right]
\label{pdl1}
\end{eqnarray}
with $\alpha ={\nu+1\over 2}$ and $\beta=1$ for $S$ real symmetric, $\beta=2$ for $S$  complex Hermitian.
Note here $P_{x}$ is subject to following boundary condition: $P_{x} \to 0$ for $x_n \to [0, \infty )$ for $n=1 \to N$; this follows because the higher order moments of the ensemble density are assumed to be negligible. 
Hereafter, unless required for clarity, we use the notation $f(x)$  for $f(x_1, \ldots, x_N)$ for any arbitrary function $f$.

The above equation describes the diffusion of $P_{x}(x, \tau)$, with a finite drift, from an arbitrary initial state $P_{x}(x_0,\tau_0)$ at $\tau=\tau_0$. In limit $\frac{\partial P_{x}}{\partial \tau} \rightarrow 0$ or $\tau\rightarrow \infty$, the diffusion approaches a unique steady state: 

\begin{eqnarray}
P_{x}(x; \infty) = C_N \; \prod_{m < n=1}^N |x_m -x_n|^{\beta}  \; \prod_{k=1}^N |x_k|^{\beta \alpha -1} \;  {\rm e}^{-{2 \,\gamma } \sum_{k=1}^N x_k}
\label{psch}
\end{eqnarray}
with $C_N$ as the normalization constant. The above {\it jpdf} of the eigenvalues corresponds to that of a stationary Wishart ensemble ({ representing an ergodic state}) and is  consistent with the expectation: the  limit  ${\partial \rho\over  \partial \tau} \to 0$ of eq.(\ref{ch8}) corresponds to   ${\partial P_{x} \over  \partial \tau} \to 0$ for eq.(\ref{pdl1}), and, with $\rho$  approaching   stationary Wishart ensemble density in this limit,  $P_{x}$ is expected to approach corresponding {\it jpdf} of the eigenvalues.  We note that eq.(\ref{pdl1}) can also be derived by an exact diagonalization of eq.(\ref{ch8}) (following the similar route as discussed in \cite{ptche} for the chiral ensembles).

As mentioned in section II, the $(N+\nu) \times (N+\nu)$  matrix $W=C \cdot C^{\dagger}$ has $(N+\nu)$  eigenvalues, with $\nu$ of them exactly zero and  the rest of the $N$ eigenvalues exactly the same as those of $S$. At this stage, it is natural to query whether the zero eigenvalues of $W(\tau)$  could become non-zero after perturbation? Indeed it depends on the nature of the perturbation. As our analysis is in based on perturbation of $C(\tau)$ and thereby its singular values, this implies that (i) the non-zero eigenvalues of both $W(\tau)$ and $S(\tau)$ remain same, (ii) zero eigenvalues of $W(\tau)$ remain zero for any arbitrary perturbation strength $\tau$. More explicitly, the $\nu \times \nu$ block of zero eigenvalues of $W$ do not participate in dynamics and therefore does not affect the {\it jpdf} $P_{x}(x,\tau)$

The  $n$-level correlation $R_n(x_1,...,x_n;Y)$ i.e. the 
probability density for $n$ levels  to be at $x_1,\ldots, x_n$ irrespective  of the position of 
other $N-n$ levels, is defined as ${\it R}_n(x_1,...,x_n; \tau)={N!\over (N-n)!} \; \int {\rm d}x_{n+1}...{\rm d}x_N  \; 
P(x_1,..,x_N;\tau)$.  A  knowledge of $R_n$ leads to  ensemble averages of various physical properties of interest. Explicit forms of $R_n$ for many invariant ensembles (i.e stationary limits $\tau \to \infty$) have already been derived  in \cite{me, haak}.

In principle, the $\tau$ dependence of $R_n$ can be derived by  a direct integration of eq.(\ref{pdl1}). The evolution of $R_1$ and $R_n$, for $n >1$,  occurs on the scales determined by $\tau-\tau_0 \sim \Delta_x(x)^2$ with $\Delta_x(x)$ as the local mean level spacing at the energy $x$; it is therefore preferable to consider rescaled correlations ${\mathcal R}_n(r_1,..,r_n;\Lambda)= \lim_{ N\rightarrow \infty} \;\Delta_x^n \; R_n(x_1,..,x_n; Y)$
with $r_n = {(x_n-x)\over \Delta_x(x)}$ as the rescaled spectrum. The crossover in $R_n$ and therefore other spectral fluctuation measures are governed by the rescaled parameter   $ \Lambda(\tau, x)={x \; (\tau-\tau_0) \over \Delta_x^2}$;  the  local behaviour of ${\mathcal R}_n$ here manifests through the energy dependence of $\Lambda$. The $\Lambda$-governed evolution of unfolded correlations, from an arbitrary initial condition, can be given as
\begin{eqnarray}
{\partial {\mathcal R}_n \over\partial \Lambda} &=& \sum_j {\partial^2  {\mathcal R}_n \over \partial r_j^2}-\beta \sum_{j\not=k} {\partial \over \partial r_j} \left({r_j \, {\mathcal R}_n \over {r_j-r_k}}\right) -\beta \sum_{j=1}^n {\partial \over \partial r_j} \int_{}^{} {r_j {\mathcal R}_{n+1} \over {r_j-r}} \; {\rm d}r +  \sum_{j=1}^n  {\partial \over \partial r_j} \left(2 \gamma r_j  -\beta \alpha  \right) {\mathcal R}_n
\label{rn}
\end{eqnarray}
where $\alpha=(\nu+1)/2$ \cite{pslg}. The above equation has been obtained by imposing the conditions $x_j P_x =0$ and  ${\partial (x_j P_x)\over \partial x_j} +(2 x_j  -\beta \alpha) P_x=0$. Additionally the correlations are  assumed to be  localized around spectral scale $x$ (i.e the local stationarity condition $\sum {\partial {\mathcal R}_n \over \partial r_j}=0$ along with the assumption $R_1(x_k) \approx R_1(x)$ for all $k=1,\ldots, n$)  and are separable: ${\mathcal R}_{n+1}(r_1, \ldots, r_n, r_{n+1}) \to {\mathcal R}_n(r_1, \ldots, r_n)$ as $r_{n+1} \to \infty$ \cite{sp}.  Here the limits $\Lambda=0, \infty$ correspond to the initial and the stationary state for the spectral statistics, respectively.   The stationary solution can be obtained by substituting $  {\partial {\mathcal R}_n \over \partial \Lambda}=0$ in eq.(\ref{rn}) which leads to $ {\partial {\mathcal R}_n\over \partial r_j}-\beta \sum_{k; k\not=j}  \left({{\mathcal R}_n \over {r_j-r_k}}\right) -\beta  \int_{}^{} {{\mathcal R}_{n+1} \over {r_j-r}} \; {\rm d}r = 0$.

Eq.(\ref{rn}) is analogous to the diffusion equation for a symmetry breaking process in the space of standard Wishart matrices, with $\Lambda$ appearing as a symmetry breaking parameter, leading to crossover from one symmetry class of 
the standard Wishart ensembles to another  \cite{sp, pslg, gu1}. Its solution  for different symmetry classes chosen as the initial conditions are discussed in \cite{sp, gu2}.  Another route to derive the solutions is by mapping of eq.(\ref{pdl1}) for $P_x$ to a Schrödinger equation in imaginary time \cite{ap2, gu2}. The complexity space mapping facilitates a direct application of those solutions for generalized Wishart process if the initial condition is same. (We recall here that a generalized Wishart process can also start from a standard Wishart ensemble as an initial condition). Unfortunately the studies \cite{sp, ap2, gu2} focussed exclusively on standard Wishart ensembles as initial conditions.  The solution for eq.(\ref{rn}) for many initial conditions relevant for generalized Wishart processes is therefore still an open question.

Extensive studies on complex systems during past few decades have repeatedly indicated that the complexity, irrespective of its origin, often leads to connection  of statistical properties  among widely system systems. This observation is again validated by the form of eq. (\ref{rn}) that is analogous to those obtained earlier for symmetry breaking  processes in the space of matrices taken from Gaussian and circular ensembles \cite{pcirc, fkpt, ap1, ap2} as well as their multiparametric versions (see \cite{pvalla} and references therein). The definition of $\Lambda$ for different processes however depends on the underlying matrix constraints as well as  the local mean level spacing at the energy range of interest. Indeed as the energy-dependence of  $\Lambda$ originates from  $R_1$,  the first step towards a detailed spectral statistics is to derive an explicit formulation  of $R_1(\tau)$.

\section{Evolution of  $R_1(x; \tau)$}

 Differentiating eq.(\ref{rr0}) with respect to $\tau$ and subsequently using eq.(\ref{pdl1}), the $\tau$- governed 
evolution of $R_{1}$ can be described as (details in section IV of {\it supplemental material} \cite{sup})

\begin{eqnarray}
\frac{\partial R_{1}}{\partial \tau} = \frac{\partial^2 x R_{1}}{\partial x^2} + \frac{\partial}{\partial x}  (2 \gamma x - \beta \alpha) R_{1}
     -  \beta \frac{\partial  }{\partial x} \bigg({\bf P}\int \frac{{x \; R}_{2}(x,x')}{x-x'} \, de' \bigg) 
\label{rr2}     
\end{eqnarray}     
with symbol ${\bf P}$ implying the principle part of the integral and ${R}_{2} \equiv {R}_{2}(x,x')$ as the two point correlation of the eigenvalue $e$ with another real eigenvalues $e'$.  Further, using the approximation ${R}_{2}(x, x')  \approx R_{1}(x) \,  R_{1}(x')$ and neglecting the term   $ \frac{\partial^2 R_{1}}{\partial x^2} $ as well as $\beta \alpha$ (as both are $O(N)$ smaller than other terms), eq.(\ref{rr2}) can further be approximated in large $N$ limit as 
\begin{eqnarray}
 \frac{\partial R_{1}}{\partial \tau} =  \frac{\partial}{\partial x} \bigg(2 \gamma x - \beta c_0 - {\beta} \;  {\bf P}\int \frac{{x \; R}_{1} (x)}{x-x'} \, dx' \bigg) \, R_{1}(x)
\label{rr3}     
\end{eqnarray}   
with $c_0 = \lim_{N \to \infty} {\nu+1\over 2 N}$. 

As mentioned in previous section,  the ensemble described by eq.(\ref{rhoz}) approaches the standard Wishart ensemble in $\tau_1  \to \infty$ limit. The latter also corresponds to steady state limit  of eq.(\ref{rr3}) and its solution approaches the spectral statistics of the standard Wishart ensemble with $R_1(x) \to {1\over 2 \pi x} \sqrt{(N x_u -x)(x- N x_l)}$ where $x_{u}, x_{l}$ denote  the upper and lower spectral edges: $x_{u}= (1+ {1\over \sqrt{c}})^2, x_{l}= (1- {1\over \sqrt{c}})^2$ with $c={N\over N+\nu}  \le 1$. For $c < 1$, $R_1(x)$ vanishes at both the edges. For $c=1$,  the upper edge $x_u \to 4$ and the lower edge approaches the  hard edge limit i.e $x_l=0$,  with $R_1(x)$ diverging as $x^{-1/2}$. 

\subsection{Solution of Eq.(\ref{rr3})}

To solve eq.(\ref{rr3}), we now consider the standard resolvent approach. For brevity,  hereafter the initial condition is set at $tau=\tau_0= 0$.  The resolvent $G(z, \tau)$ is defined as the Stieltjes transform of $R_1$, 
\begin{equation}
G(z, \tau)=\int_{\mathbb R}\frac{R_1(x, \tau)}{z-x} \,dx .
\label{gz0}
\end{equation}
where $z=x+i\varepsilon$ with $\varepsilon>0$ implying
\begin{equation}
G_\varepsilon(x, \tau) =   \lim_{\epsilon\to 0} G(x+i\epsilon; \tau)=\int_{\mathbb{R}}
\frac{R_1(y; \tau)}{x-y}\,d y-i\pi R_1(x; \tau)
\label{gr0}
\end{equation}

The spectral density $R_1(x, \tau)$ can now be obtained from the imaginary part of $G(x+i\epsilon, \tau)$
\begin{equation}
R_1(x; \tau) = -{1\over \pi}   \lim_{\epsilon\to 0}  {\rm Im}  \; G(x+i\epsilon; \tau)
\label{gr}
\end{equation}

Eq.(\ref{rr3}) along with the definition in eq.(\ref{gr0}) 
leads to $G(z, \tau)$ satisfying  a Burgers-type equation in $z$ \cite{sp}, 
\begin{equation}
 \frac{\partial}{\partial \tau} G(z, \tau)=\frac{\partial}{\partial z}\!\left[(2 \gamma z -\beta \, c_0) G(z,\tau) -\frac{\beta}{2} z \, G^2(z,\tau)
\right],
\label{gz1}
\end{equation}
For clarity, hereafter we choose $\gamma=1/2$ and  consider the case $\beta=1$. 
The results for $\beta=2$ can be derived following similar steps.

 For a partial differential equation of type $\frac{\partial G}{\partial \tau}+a \; 
\frac{\partial G}{\partial z}=b$, the characteristic equations can be given as  $\frac{dz}{d \tau}=a(z,G)$ and  $\frac{dG}{d \tau}=b(z,G)$. Rewriting eq.(\ref{gz1})  as $\frac{\partial G}{\partial t}+(z(G-1)-c_0) \; \frac{\partial G}{\partial z}= G-\frac{1}{2} G^2$, with $t=\tau$, and using the analogy, we have

\begin{eqnarray}
\frac{dG}{d \tau}= G-\frac{1}{2} G^2= G\left(2 \gamma -\beta \frac{ G}{2}\right), \qquad {\frac{dz}{d \tau}= z(\beta G- 2 \gamma) + \beta c_0,}
\label{gz2}
\end{eqnarray}

To solve the eq.(\ref{gz2}) for an arbitrary initial condition $G(z,0)=G_0(z)$, we proceed as follows. Assuming that  the characteristic start from $z(0)=z_0$ at $\tau=0$.  we then have $G(0)=G_0(z_0)$ along that characteristic. A general solution of eq.(\ref{gz2}) along the characteristics can now be given as 

\begin{eqnarray}
G(z, \tau) = \frac{4 \gamma \, e^{2 \gamma t} \, G_0(z_0)}{4 \gamma + \beta (e^{2 \gamma t}-1)G_0(z_0)}.
\label{g1}
\end{eqnarray}
and 
\begin{eqnarray}
z=2 (\eta z_0 + c_0 \sigma^2) \, \frac{\eta +  \sigma^2 \, G_0(z_0)}{2 \eta +  \sigma^2 \, G_0(z_0)}
\label{z1beta}
\end{eqnarray}
with $\eta=e^{-2 \gamma t}, \sigma^2 ={\beta \over 2 \gamma}(1-\eta)$. 
Here the initial value $z_0$ labels the curves in the $(z, {\tau})$-plane: $t \mapsto z(z_0, {\tau})$ with  evolution of $G$ described by  a logistic equation along each curve. The nonlinear eq.(\ref{gz1}) therefore reduces to transport of characteristics in $z$, and logistic growth along each characteristic.

To simplify the calculations, hereafter we consider the fixed $\nu$ case, thereby implying $\lim_{N \to \infty} c_0 =0$ and  $\gamma=1/2$ and $\beta=1$. For these values, $z$ further  simplifies as
\begin{eqnarray}
z=(1/4) z_0 \, e^{-\tau} \left(2+(e^{\tau}-1) \, G_0(z_0) \right)^2
\label{z1}
\end{eqnarray}

Eq.(\ref{g1}) gives $G$ along the characteristic labeled by $z_0$ and  eq.(\ref{z1}) describes the dynamics of the initial point $z_0$ with $\tau$. We therefore have a  solution  $(z,G)=(z(z_0,{\tau}), G(z_0,{\tau}))$ in terms of a parameter $z_0$ that labels the initial point of the characteristic curve; here each $z_0$-value labels one trajectory in the $(z, {\tau})$-plane. 
An explicit solution for $G(z, {t})$ can in principle be obtained by inverting eq.(\ref{z1}) leading to $z_0 = z_0(z)$ and substituting it in eq.(\ref{g1}). But usually the inversion cannot be done analytically and the parametric solution remains the only available option which can be analyzed numerically.

 \subsection{Stationary Solution of Eq.(\ref{rr2})}
The stationary solution  $G(z, {\tau})=G_{\infty}(z)$ can be obtained directly from  eq.(\ref{gz1}). 
by substituting $\partial_{\tau} G =0$, 
\begin{eqnarray}
0=\partial_z \left((z-c_0) G_{\infty}  -\frac z2 G_{\infty}^2\right).
\label{ginf}
\end{eqnarray}
The above on solving gives $ (z-c_0) \, G_{\infty}-\frac{z}{2} G_{\infty}^2=C$ with $C$ as a constant of integration.

Using eq.(\ref{gr}) along with the above equation, we now have
\begin{equation}
R_1(x; \infty)  = {1\over 2 \pi x}  \sqrt{(x_{max} -x)(x-x_{min})}, \qquad,  x_{min} \le x \le x_{max}
\label{gr1}
\end{equation}
where $x_{max}= C(\sqrt{1+c_0}+1)$ and $x_{min}= C(\sqrt{1+c_0}-1)$.

The normalization condition $\int_0^{\infty} R_1(x; \infty) \; {\rm d}x =N$  gives $C=N$. Eq.(\ref{gr1}) corresponds to the Marcenko-Pastur distribution with its edges at $x=x_{max}, x_{min}$  and is consistent with the spectral density for standard Wishart matrix ensemble $C^{\dagger} C$.  The latter is indeed expected in $\tau \to \infty$ limit of the ensemble $\rho_s(S)$.

\subsection{Non-Stationary Solutions of Eq.(\ref{rr2})}
 
 Here we consider some protypical examples for the initial condition $G(z,0)=G_0(z)$.

\vspace{0.1in}

\vspace{0.1in}

{\bf (i) Delta function initial condition:}  From eq.(\ref{gz0}), the Stieltjes transform for an initial condition   $R_1(x; 0) =\delta(x+\kappa)$,  is $G_0(z_0)=\frac{1}{\kappa+z_0}$. As discussed in section VII of \cite{sup}, the parametric solution for $R_1(x,\tau)$ in this case is 
\begin{eqnarray}
R_1(x_0, y_0, \tau) &=&  \frac{2 y_0 \; ((\kappa +x_0)^2 +  y_0^2) \; e^{\tau}} {[(\kappa +x_0)^2 +  y_0^2  + \mu (\kappa + x_0)]^2 + \mu^2 y_0^2}
\label{bx1}
\end{eqnarray}
with $y_0 > 0$ to ensure $R_1 >0$. Here rhe parameters $x_0, y_0$ can be obtained as functions of $x$ by solving following equations 
\begin{eqnarray}
{\kappa + x_0  \over (\kappa +x_0)^2 +  y_0^2} &=& -{4 (\kappa -\mu) \over 3 \kappa \mu} - {1\over 2} \; \left( Q_1 + Q_2 \right) \label{psii1}\\
 {y_0 \over (\kappa +x_0)^2 +  y_0^2} &=& \mp { \sqrt{3} \over 2} \; \left(Q_1-Q_2\right) 
\label{psi1}
\end{eqnarray}
where $\mu=e^{\tau} -1$, $Q_1 =\left( \sqrt{{r^2\over 4} +{p_0^3 \over 27}} - {r \over 2} \right)^{1/3}$, 
$Q_2=\left( - \sqrt{{r^2\over 4} +{p_0^3 \over 27}} - {r \over 2} \right)^{1/3}$ with $p_0$ and $r$ defined in 
terms of $x$ and $\tau$,
\begin{eqnarray}
p_0 &=& - {4 [(\kappa - \mu)(\kappa -4 \mu)  + 3 \kappa x e^{\tau})] \over 3 \kappa^2 \mu^2}, \\
r &=& {4 [32 (\kappa - \mu)^3 - 36 \kappa (\kappa -\mu) (\kappa -\mu - x e^{\tau}) -27 \kappa^2 \mu)] \over 27 \kappa^3 \mu^3}
\label{zz3}
\end{eqnarray}
 
 The $-ve$ sign in eq.(\ref{psi1}) is applicable for $\kappa$ values leading to $Q_1 > Q_2$ and  $+ve$ sign for $\kappa$ values leading to $Q_1 < Q_2$.

Solving eqs.(\ref{psii1}, \ref{psi1}) gives $x_0, y_0$ as functions of $x$; the latter on substitution in eq.(\ref{bx1}) gives $\rho(x,t)$.

\vspace{0.1in}

{\bf (ii) Single edge Marchenko-Pastur type initial condition:} 
The Marchenko-Pastur type spectral density with a single edge at $z=a$ can be given as $R_1(x, 0) ={\lambda\over \pi} \sqrt{\alpha-x\over x}$, with its Stieltjes transform  as  $G_0(z) = \lambda\left(1 - \sqrt{1 - \frac{\alpha}{z}}\right)$. As discussed in section VII of \cite{sup}, the solution for $R_1(x, \tau)$ in this case is 

\begin{eqnarray}
R_1(x, \tau) = \frac{\lambda}{\pi (1+ \beta)} \sqrt{\frac{\alpha(1+\beta) -x e^{\tau}}{x e^{\tau}}}
\label{b0}
\end{eqnarray}
supported on $x \in (0, \alpha e^{-t} (1 + \beta))$ with $\beta=\lambda (e^{\tau}-1)$.
As clear from the above,  the lower and upper edges can  be given as 
 \begin{eqnarray}
 x_-(t) =0,  \hspace{0.5in} x_+(t) = \alpha e^{-t} (1+\beta) = \alpha \lambda + \alpha (1- \lambda) e^{-t}
\end{eqnarray}
As a check, we note that $x_+(0) = \alpha$ (a branch point of $G_0$) leads to correct initial density $R_1(x, 0)$.  Further, the upper edge shift with time, approaching a fixed value at $t \to \infty$ i.e $x_+(\infty) = a \lambda$.

\vspace{0.1in}

{\bf (iii) Double edge Marchenko-Pastur type initial condition} For Marchenko-Pasture type  initial condition  $R_1(x; 0) ={\lambda\over x} \sqrt{(d-x)(x-c)}$ with $x \in (c,d)$, $c < d$ with both $c, d$ real,  its Stieltjes transform, from eq.(\ref{gr0}), is $ G_0(z) ={\pi\over z} \; \left(z - (\sqrt{cd}+S(z)) \right)$ with $S(z)=\sqrt{(z-c)(z-d)}$.

For $x_0 \in(c,d)$ where $x_0 =x$ at $\tau=0$, the above leads to an explicit branch-cut form 
\begin{eqnarray}
R_1(x, \tau) = -{1\over \pi} \text{Im} G(z,\tau)=
\frac{4 \lambda e^{\tau} x_0 \sqrt{(x_0-c)(d-x_0)}}{
((2+\beta) x_0 -\beta \sqrt{cd})^2 + \beta^2 (x_0-c)(d-x_0)}
\end{eqnarray}
where $x_0 =x_0 (x,t)$ is given by the relation
\begin{eqnarray}
x_0 ={ (\omega + 4 e^{\tau} x) \pm \sqrt{  (\omega + 4 e^{\tau} x)^2 - 8 c d \beta^2 (4 + 4 \beta + 2 \beta^2)} \over 2(4 + 4 \beta + 2 \beta^2)}.
\label{qqq8}
\end{eqnarray}
with $\omega = 2 \beta(2+\beta) \sqrt{cd} + \beta^2 (c+d)$,  $\beta= \lambda \mu$ and $\mu=(e^{\tau}-1)$. Here the appropriate sign in the above solution corresponds to the one that ensures $x_0 \in [c,d]$. 

To determine the support of $\rho(x,t)$, we impose the condition $x_0$ to be real. The latter in turn leads to condition  $(\omega + 4 e^t x)^2 \ge (8 c d \beta^2 (4 + 4 \beta + 2 \beta^2))$ or,  equivalently, 
$(\omega + 4 e^t x)  \ge  \pm \sqrt{(8 c d \beta^2 (4 + 4 \beta + 2 \beta^2))}$.

\vspace{0.1in}

{\bf (iv) Semicircle:} The  Stieltjes transform for a semiclrcle type initial  condition $R_1(x,0) = { 1\over 2 \pi} \sqrt{4 - z^2}$  corresponds to $G_0(z) = \frac{z - \sqrt{z^2-4}}{2}$. As discussed in section VII of \cite{sup}, the parametric solution for $R_1(x,t)$ can be given as 
\begin{eqnarray}
R_1(x, \tau) = \left({2 \over \pi}\right) \frac{e^{\tau} \sqrt{4 - z_0^2}}{\mu^2 + 2 \mu z_0 + 4}
\label{br5}
\end{eqnarray}
with $z=z_0$ at time $t=0$. As clear from the above, $z_0$ must be real as well lying between $\pm 2$ for $R_1$ to be a valid probability density.  Writing $z_0=x_0$, we have three possible solutions for $x_0(x,t)$, labelled below as $x_{0,n}$,
 \begin{eqnarray}
x_{0,n} = - {4 \over 3 \mu} + {2\sqrt{6 \mu^2 -8} \over 3 |\mu| }\cos\left(\theta-{2 \pi n \over 3} \right)
\label{zzz4}
\end{eqnarray}
with $\theta = {1\over 3} \cos^{-1} \left({3 q \over 2 p} \sqrt{-3 \over p}\right)$ and $n=1,2,3$. Here the physically relevant solution is the one that gives $-2 \le x_0 \le 2$ for finite $t$  and  $x_0=x$ for $t=0$. The  condition $\rho(x,0) =0$ gives the supporting edges for $\rho(x,t)$ at $t=0$ as $x_0 = x(0) =\pm 2$.

\vspace{0.1in}

{\bf (v) Gaussian initial condition:} For the initial spectral density $R_1(x,0) \approx \frac{a}{\sqrt{2\pi}s}e^{-x^2/(2s^2)}$, the Stieltjes transform from eq.(\ref{gr}) is $G_0(z)= -i\kappa\cdot\sqrt{2}\cdot w(\zeta)$ where $w(\zeta) = e^{-\zeta^2}\text{Erfc}(-i \zeta)$, $\zeta = \frac{z}{\sqrt{2}s}$ and $\kappa = \dfrac{a\sqrt{\pi}}{2\sqrt{2}s}$.
As discussed in section VII of \cite{sup}, the evolved $R_1(x,t)$ in this case is
\begin{eqnarray}
R_1(x, \tau) = \frac{a}{\sqrt{2 \pi s^2}}\cdot\frac{e^{\tau}\,\text{Re}\!\left[w\!\left(\dfrac{xe^{\tau}}{\sqrt{2}s\,v^2}\right)\right]}{|v|^2}
\label{gog2}
\end{eqnarray}
where complex function $v = v(x, \tau)$ is the solution of 
\begin{eqnarray}
w\!\!\left(\frac{x e^{\tau}}{\sqrt{2}s\cdot v^2}\right) = i  \frac{ 2\sqrt{2}s (v-1)}{a\sqrt{\pi} (e^{\tau}-1)}, 
\label{gog3}
\end{eqnarray}
with $\text{Im}(v)<0$ selecting the physical branch.  
The above equation gives
 $\text{Re}\! \left[w\!\!\left(\frac{x e^{\tau}}{\sqrt{2}s\cdot v^2}\right) \right] =
 \frac{ 2\sqrt{2}s}{a\sqrt{\pi} (e^{\tau}-1)} \text{Im}\, v$. The latter on inserting in eq.(\ref{gog2}) gives 
 \begin{eqnarray}
R_1(x,\tau) =  \frac{e^{\tau}}{ (e^{\tau}-1)}  \; \frac{\text{Im}\, v}{{2 \pi |v|^2}}
\label{gog5}
\end{eqnarray}
with $v$ defined  by  eq.(\ref{gog3}). But,  with $v$ appearing both  sides, eq.(\ref{gog3}) is a transcendental equation and $v$ can not be determined explicitly in an elementary closed form;  It can however be determined by solving eq.(\ref{gog3}) numerically. Alternatively a substitution of $u =\frac{Q_1}{v^2}$ with $Q_1=\frac{x e^{\tau}}{\sqrt{2}s}$, $Q_2=\frac{ 2\sqrt{2}s}{a\sqrt{\pi} (e^{\tau}-1)}$,  reduces eq.(\ref{gog3}) as $w(u)=i\, Q_2  \left(\sqrt{Q_1 \over u} -1 \right)$. Solving the latter relation for a fixed $Q_1, Q_2$ gives  $u$ and thereby $v$.

For small $\tau$, eq.(\ref{gog2}) can however be simplified as a Gaussian with shrinking width and  growing height,
\begin{eqnarray}
R_1(x, \tau) 
&=& \frac{a \, e^{\tau}}{\sqrt{2\pi}s} \, e^{-g^2 \, x^2}\!\left[1 - \frac{4\kappa \mu}{\sqrt{\pi}} \; f(g x) + {\kappa^2\mu^2\over \pi}\left(12 \; (f(g x))^2 - \pi e^{-2 g^2 x^2}\right)+O(\mu^3)\right]
\label{eq3}
\end{eqnarray}
where $X = g x $ with $g=\frac{e^{\tau}}{s \sqrt{2}}$ and $f(x)$ as the Dawson function: $f(x) =e^{-x^2}\int_0^x e^{u^2}du$.


\section{Diffusion of the Extreme Eigenvalues}

Eq.(\ref{ex1}) and eq.(\ref{ex1m}) define the probability density $P_{max}(y)$ and $P_{min}(y)$  that  the eigenvalues are subject to an upper/lower bound $y$ respectively. These definitions along with eq.(\ref{pdl1}) can now be used to derive the probability densities of largest and smallest eigenvalues.

\subsection{Diffusion of the largest eigenvalue}

Assuming that one of the eigenvalues e.g. the $n^{th}$ eigenvalue $x_n$ takes a fixed upper value $y$ while all the rest  lie below the bound $y$ i.e  $x_k < y$ for $k \not=n$, the related probability $P_n$ can be given as 

\begin{eqnarray}
P_{n} (x_n = y) &=&  \int_{0}^y {\rm d}x_1 \ldots \int_{0}^{\infty} {\rm d}x_n \ldots  \int_{0}^y {\rm d}x_{N}  \; \delta(y -x_n) \, P_x  \\
&=& \int_{0}^{\infty} d\Omega  \,  \left( \prod_{k=1; \not=n}^N f_k \right) \,  \delta(y-x_n) \, P_{x} 
\label{ex2}
\end{eqnarray}
where, for brevity, we use the notations   $f_n \equiv \Theta(y-x_n)$,  $d \Omega \equiv   \prod_{k=1}^N  {\rm d}x_k$ and 
$\int_{0}^{\infty} {\rm d}\Omega \equiv \int_{0}^{\infty} {\rm d}x_1 \ldots  \int_{0}^{\infty} {\rm d}x_{N}$.
As the largest eigenvalue  can be any one of the $N$ eigenvalues, the total probability that the largest eigenvalue is $y$
\begin{eqnarray}
P_{\rm lg} (y) &=&  \sum_{k=1}^N P_k(y) =  {d P_{max} \over dy}. 
\label{ex3}
\end{eqnarray}
 The second relation above leads to $P_{max}$ (also referred as the cumulative distribution of largest eigenvalue).

Eq.(\ref{ex1}) along with eq.(\ref{ex3}) can further be used to derive the $\tau$-dependence of $P_{\rm lg} (y)$. 
Differentiating both sides of the eq.(\ref{ex1})  gives
\begin{eqnarray}
{\partial P_{max}\over \partial \tau}
&=&  \int_{-\infty}^{\infty} {\rm d}\Omega  \;   \left( \prod_{k=1}^N f_k \right) \; {\partial P_x\over \partial \tau}
\label{ex4}
\end{eqnarray}

 Substitution of eq.(\ref{pdl1})  in the right side of eq.(\ref{ex4}) leads to 

\begin{eqnarray}
{\partial P_{max}\over \partial \tau} &=&   {\partial   \over \partial y} \left(y  {\partial P_{max} \over \partial y} \right)  -\left(\beta \alpha - 2 \gamma y \right) \, {\partial P_{max} \over \partial y}  - F(y)
\label{ex17}
\end{eqnarray}
where $\alpha ={\nu+1\over 2}$ and
\begin{eqnarray}
F(y) = {\beta}  \,  \sum_{k=1}^N  J_k(y)  +  y \, \sum_{k=1; \not=n}^N  \, P_{nk}(y) 
\label{xx18}
\end{eqnarray}
with
\begin{eqnarray}
P_{nk}(y) &=& \int_{0}^{\infty} {\rm d}\Omega \;  \delta(y-x_k) \,\delta(y -x_n) \, \left( \prod_{r=1; \not=n, k}^N f_k \right)  P_x
\label{pnk}
\end{eqnarray}
and 
\begin{eqnarray}
J_n &=& \int_{0}^{\infty} d\Omega   \;   \left( \prod_{k=1; \not=n}^N f_k \right)  \; \delta(y-x_n) \;  \left(\sum_{m \not = n}^N  {y\over y-  x_m} \right)  \, P_{x} , 
\label{jn}
\end{eqnarray}
As $y > x_m$ for all $m \not=n$, we can approximate $\sum_{m \not = n}^N {y\over y-  x_m} = \sum_{m \not = n}^N (1+ {x_m\over y} + O(({x_m\over y})^2)) = (N-1) + {1\over y} ( {\rm Tr} \, G - x_n) $ where  $ {\rm Tr} (G) = \sum_{m}^N x_m$. This on substitution in $J_n$ gives
\begin{eqnarray}
J_n &=& (N-1) \, P_n +{1\over y} \, \int_{0}^{\infty} d\Omega   \;   \left( \prod_{k=1; \not=n}^N f_k \right)  \; \delta(y-x_n) \;  \left( {\rm Tr} \, G - x_n \right)  \, P_{x} , \nonumber \\
&=& (N-1) \, P_n + { \left( T_n -y  \, P_n \right)  \over y} \,   
\label{jn}
\end{eqnarray}
where  we have used eq.(\ref{ex2}) and  $T_n \equiv T_n(y, \tau)$ is defined as the ensemble average of trace of $G$ subjected to the constraint $x_1, x_2, \ldots, x_N \le y$,
\begin{eqnarray}
T_n(y, \tau) &=& \langle {\rm Tr} (G) \rangle_{y=x_n} = \int_{0}^{\infty} d\Omega   \;   \left( \prod_{k=1; \not=n}^N f_k \right)  \; \delta(y-x_n) \;   \left({\rm Tr} \, G  \right) \, P_{x}, \nonumber \\
&=&  \int_{0}^y {\rm d}x_1 \ldots \int_{0}^{\infty} {\rm d}x_n \ldots  \int_{0}^y {\rm d}x_{N}  \; \delta(y -x_n) \, \left({\rm Tr} \, G  \right) \, P_x.
 \label{jn1}
\end{eqnarray}
Further noting that $P_{nk}(y)$ implies two eigenvalues simultaneously taking extreme value $y$ and thereby degeneracy, the probability of occurrence of such an event is negligible. Substituting the above in 
 eq.(\ref{ex17}),  we have
\begin{eqnarray}
{\partial P_{max}\over \partial \tau} & \approx & {\partial   \over \partial y} \left(y {d P_{max} \over dy} \right)   - \left( (\beta \alpha - 2 \gamma y) + \beta (N-2) \right) \, {\partial P_{max} \over \partial y}  + {\beta \over y} 
\sum_n T_n(y)  
\label{ex17}
\end{eqnarray}
To reduce the above equation in a closed form, we need to express $T_n$ in terms of $P_{max}$.  Noting that ${\rm Tr} (G) = \sum_{m=1}^N x_m < N y$, hereafter we approximate 
\begin{eqnarray}
T_n(y, \tau) \sim \eta \, N \, y \, P_n
\label{tn}
\end{eqnarray}
 with $0 < \eta <1$. Indeed for many cases of current interest where Wishart matrices appear, ${\rm Tr} (G)$ can be set to unit value (i.e same for all matrices in the ensemble). Using ${\rm Tr} (G)=1$,  we then have $T_n(y) = P_n$. Substitution of $\sum_n T_n(y, \tau) \sim \eta \, N \, y \, \sum_n P_n = \eta \,N \, y  \, {\partial P_{max} \over \partial y}$ in eq.(\ref{ex17}) now gives
\begin{eqnarray}
{\partial P_{max}\over \partial \tau} & \approx & {\partial   \over \partial y} \left(y {d P_{max} \over dy} \right)   - \left(\beta \alpha + \beta (N(1+\eta)-2) - 2 \gamma y \right) \, {\partial P_{max} \over \partial y}  
\label{ex17a}
\end{eqnarray}
Differentiating above equation with respect to $y$ and replacing ${d P_{max} \over dy}$ by $P_{\rm lg}$, we have 
\begin{eqnarray}
{\partial P_{\rm lg} \over \partial \tau} & \approx &    {\partial^2  \over \partial y^2} \left(y \, P_{\rm lg}  \right)  - {\partial \over \partial y} \left(\beta \alpha + \beta (N(1+ \eta)-2) - 2 \gamma y \right) \, P_{\rm lg}  
\label{ex17b}
\end{eqnarray}

A solution of the above equation  for an arbitrary $\tau$ leads to $P_{\rm lg} (y)$ i.e the $\tau$-dependence of the largest eigenvalue probability density.  With its left and right side dependent on different variables, it can be solved by separation of variables approach. Substitution of $P_{\rm lg}(y, \tau) = {\rm e}^{- E \tau} \;  \psi(y, E)$ in eq.(\ref{ex17}) gives 

\begin{eqnarray}
 y^3 \psi''(y) + y (2 \gamma y^2 - \mu y - 1) \psi'(y) + \left((2 \gamma +E) \, y^2 +1 \right) \, \psi(y) =0
 \label{ex18}
 \end{eqnarray}
 with $y >0$, $\mu= \beta \alpha + \beta(N(1+\eta)-2)-2$, $\alpha={\nu+1\over 2}$, $\gamma$ and $E$ as arbitrary 
 non-negative constants and the symbol $f' (y)= \frac{\partial f}{\partial y}$ for $f$ arbitrary. With $ 0 < \eta < 1$ and assuming $0 \le \nu <N$, we note that $\mu \sim \beta N$. The equation above has an essential singularity at $y=0$,  but our interest is in case $y >0$. 
 
  The $E$-values leading to a physically viable solution are determined from the boundary and normalization condition. For  solution to be well-behaved in $\tau \to \infty$ limit, we need  $E \ge 0$. Additionally the normalization condition $\int_0^{\infty} P_{\rm lg}(y, \tau) \; {\rm d}y =1$ is satisfied for $E \ge 0$.
 For $E=0$, the solution can be given as 
 \begin{eqnarray}
\psi(y, E=0)=y^{\mu+1} \; {\rm e}^{-2 \gamma y -\frac{1}{y} } \left[ C_0 + D_0 \int^y u^{-{\mu+2}}  \; {\rm e}^{2 \gamma u + 1/u } \; {\rm d}u \right]
\label{fx18}
 \end{eqnarray}
 with arbitrary constants $C_0$ and $D_0$ determined by boundary conditions.   As the integral in the second term diverges for $u=0$,  we choose $D_0=0$ and $C_0$ is given by the normalization condition.

 Assuming $E$ takes discrete values (as it is arbitrary),  we can choose  ${E\over 2 \gamma}=n$ with $n$ as a non negative integer. The choice leads to polynomial solutions that satisfy boundary conditions $\psi(y) \to 0$ for $t \to 0^+$ and $t \to \infty$.  For $E =E_n = 2 \gamma n$, an approximate solution of eq.(\ref{ex18})  for large $\mu$ and $\gamma >0$ can be given as
 
\begin{eqnarray}
\psi(y, E_n=2 \gamma n)  \approx  y^{\mu+1} \; {\rm e}^{-2 \gamma y -\frac{1}{y}  } \;   {\rm He}_n \left[{2 \gamma \over \sqrt{\mu}} \left(y - {\mu +2 \over 2 \gamma}\right)  \right] 
\label{fx19}
 \end{eqnarray}
 with its maximum $\sim {\mu+1 \over 2 \gamma}$. Here ${\rm He}_n(z)$ is the $n^{th}$ order probabilists' Hermite polynomials, subject to orthogonality relation $\int_{-\infty}^{\infty} e^{-z^2/2} {\rm He}_n(z) {\rm He}_m(z)\,dz =\sqrt{2\pi}\,n!\delta_{nm}$. For generic \(n\), the leading behavior of $\psi(y, E_n)$  for $y \to 0^+$ is $\psi(y, E_n)  \approx  y^{\mu+1} \; {\rm e}^{-1/y } {\rm He}_n \left[-{\mu+2\over \sqrt{\mu}} \right] $; with \(e^{-1/y}\) vanishing faster than any power of \(y\), this leads to $\psi(y, E_n)  \to 0$. Similarly  the large $y$ behavior is $\psi(y, E_n)  \sim  \left({2\gamma \over \sqrt{\mu}} \right)^n \;  y^{\mu+1-n} \; {\rm e}^{-2 \gamma y}$. But as the Hermite expression in eq.(\ref{fx19}) is a local large-$\mu$ approximation near \(y \sim \mu/(2\gamma)\),  \(y \to0\) and \(y \to\infty\) behavior of  $\psi(y, E_n)$ are asymptotics of the approximate expression and do not establish the endpoint behavior of the exact solution uniformly. The exact finite-$\mu$ eigenvalues require solving eq.(\ref{fx19}) with the specified self-adjoint boundary conditions and is technically complicated. With our primary focus in this work to formulate the complexity parameter based evolution of statistics,  a detailed analysis of the solution  will be treated separately in a future work.

Using the local solution in eq.(\ref{fx19}),  a general solution for $P_{\rm lg}(y, \tau)$, with $y=x_{max}$  can now be given as 
  \begin{eqnarray}
P_{\rm lg}(y, \tau |\tau_0)  &\approx & \sum_{n=0}^{\infty} {\rm e}^{-(\tau-\tau_0) E_n} \psi(y, E_n),  \label{px08}\\
&=& y^{\mu+1} \; {\rm e}^{-2 \gamma y - \frac{1}{y} } \;  \sum_{n=0}^{\infty}   C_n \; {\rm e}^{ -2 n \gamma (\tau-\tau_0)  } \,  {\rm He}_n \left[{2 \gamma \over \sqrt{\mu}} \left(y - {\mu+2 \over 2 \gamma}\right)  \right] 
\label{px8}
\end{eqnarray}
where the constants $C_n$ are determined from the initial condition $P_{\rm lg}(y, \tau_0)$ at $\tau=\tau_0$. Choosing $C_n =0$ for $n>0$, the above equation gives the $\tau \to \infty$ limit solution;  as expected, the latter is consistent with eq.(\ref{fx18}).

 For finite $\tau$,  the standard route to determine $C_n$ from a given initial condition at $\tau=\tau_0$  is by using Hermite orthogonality relation given above. With $x$ confined to positive real axis only, the route is however inapplicable in the present case. Defining $z=\frac{2\gamma}{\sqrt \mu}\left(x-\frac{\mu+2}{2\gamma}\right)$, we have 
 \begin{eqnarray}
C_n = e^{2n\gamma(\tau-\tau_0)} \sum_{m=0}^{\infty}(G^{-1})_{nm}B_m
\end{eqnarray}
with $G_{nm}=\int_{z_0}^\infty e^{-z^2/2}\operatorname{He}_n(z)
\operatorname{He}_m(z)\,dz,$ and
$B_n=\int_{z_0}^\infty
e^{-z^2/2}g(x(z))\operatorname{He}_n(z)\,dz$ with $z_0= -{\mu+2 \over \sqrt{\mu}}$;  the latter appears because $z$ has the restricted domain for $x >0$. For very large $\mu$, however, the positive-$x$ domain becomes effectively the entire real axis in the rescaled Hermite variable. The coefficients $C_n$ in eq.(\ref{px8}) can then be determined 
by using the orthogonality condition along with the initial condition $P_{\rm lg}(y , \tau_0)$ at $\tau=\tau_0$, 
\begin{eqnarray}
C_n=\frac{1}{\sqrt{2\pi}\,n!}\int_{-\infty}^{\infty}e^{-z^2/2} \, {\rm He}_n(z) \, G(z)\,dz, 
\label{cn}
\end{eqnarray}
 where $G(z)=\frac{e^{2\gamma y+1/y}}{y^{\mu+1}} P_{\rm lg}(y,  \tau_0)$ with
$z ={(y-y_c)\over \sigma}$, $y_c={2 + \mu \over 2 \gamma}$,  $\sigma =\frac{\sqrt \mu}{2\gamma}$.

For  $(\tau-\tau_0) \to \infty$, eq.(\ref{px8}) gives  the stationary limit of the maximum eigenvalue density. The existence of solution in this limit requires $C_n =0$  for $n>0$;  the latter on substitution in eq.(\ref{px8}) gives, with ${\rm He}_0(z)=1$,
  \begin{eqnarray}
P_{\infty}(y)=C_0 \, y^{\mu+1}e^{-2\gamma y-{1\over y}} 
\label{pinf}
\end{eqnarray}
with $C_0$  determined by the normalization condition $\int_0^{\infty} P_{\infty}(y) \; {\rm d}y =1$. The latter gives 
$C_0=\frac{(2\gamma)^{(\mu+2)/2}}{2 \, K_{\mu+2}(2\sqrt{2\gamma})}$. Reemphasizing that eq.(\ref{px8}) describes only a local large-$\mu$ approximate solution near $y \sim \frac{\mu}{2\gamma}$ with $\mu \sim N$,  we note that the solution in eq.(\ref{pinf}) is  a good approximation near $y \approx y_c$ only.

\subsection{Diffusion of the smallest eigenvalue}

Eq.(\ref{ex1m}) defines the probability density $P_{min}$ that  the eigenvalues are subject to a lower bound $y$ (i.e $x_1, x_2, x_3 \ldots x_N \ge y$). Further assuming that one of the eigenvalues e.g. the $n^{th}$ eigenvalue $x_n$ takes a fixed lower value $y$ while all the rest of them lie above the bound $y$ i.e  $x_k > y$ for $k \not=n$, the related probability ${\mathcal P}_n$ can be given as 

\begin{eqnarray}
{\mathcal P}_{n} (x_n = y) 
&=& \int_{0}^{\infty} d\Omega  \,  \left( \prod_{k=1; \not=n}^N g_k \right) \,  \delta(y-x_n) \, P_{x} 
\label{ex2}
\end{eqnarray}
with $g_n \equiv \Theta(x_n-y)$. As the smallest eigenvalue here again  can be any one of the $N$ eigenvalues, the total probability that the smallest eigenvalue is $y$ is
\begin{eqnarray}
P_{\rm sm} (y) &=&  \sum_{k=1}^N {\mathcal P}_n(y) = - {d P_{min} \over dy}. 
\label{exl3}
\end{eqnarray}
 The $2nd$ relation above leads to $P_{min}$ also referred as the cumulative distribution of smallest eigenvalue.
Following the same route as for $P_{\rm lg}$, the evolution equation for the probability density of the smallest eigenvalue of $G$ can now be derived. 
\begin{eqnarray}
{\partial P_{min}\over \partial \tau} &=&  - {\partial   \over \partial y} \left(y  {\partial P_{min} \over \partial y} \right)  + \left(\alpha - 2 \gamma y \right) \, {\partial P_{min} \over \partial y}  - {\mathcal F}(y)
\label{ex17}
\end{eqnarray}
where $\alpha ={\nu+1\over 2}$ and
\begin{eqnarray}
{\mathcal F}(y) = {\beta}  \,  \sum_{k=1}^N  {\mathcal J}_k(y)  +  y \, \sum_{k=1; \not=n}^N  \, {\mathcal P}_{nk}(y) 
\label{xxm18}
\end{eqnarray}
with
\begin{eqnarray}
{\mathcal P}_{nk}(y) &=& \int_{0}^{\infty} {\rm d}\Omega \;  \delta(y-x_k) \,\delta(y -x_n) \, \left( \prod_{r=1; \not=n, k}^N g_k \right)  P_x
\label{pnk}
\end{eqnarray}
and 
\begin{eqnarray}
{\mathcal J}_n &=& \int_{0}^{\infty} d\Omega   \;   \left( \prod_{k=1; \not=n}^N g_k \right)  \; \delta(y-x_n) \;  \left(\sum_{m \not = n}^N  {y\over y-  x_m} \right)  \, P_{x} , 
\label{jnm}
\end{eqnarray}

But as here $y < x_m$ for all $m \not=n$,  we now approximate $\sum_{m \not = n}^N {y\over y-  x_m} = - \sum_{m \not = n}^N {y\over x_m} (1+ {y \over x_m} + O(({y\over x_m})^2))$. Keeping only the first order term, we have $\sum_{m \not = n}^N {y\over y-  x_m} \approx  - y \sum_{m \not = n}^N {1\over x_m} -(N-1)$.  Further, with $x_m > y$ for $m \not=n$, we have $0 \le \sum_{m \not = n}^N {1\over x_m} < \frac{N-1}{y}$. This suggests  following approximation: $\sum_{m \not = n}^N {1\over x_m} \approx \frac{\chi (N-1)}{y}$ with $0 < \chi < 1$. The above on substitution in eq.(\ref{jnm}) gives 
${\mathcal J}_n \approx -(N-1)(1+\chi) {\mathcal P}_n$. As the probability of two eigenvalue taking the lowest value simultaneously is quite small, the contribution from ${\mathcal P}_{nk}$ can be neglected. Incorporating the above approximations gives ${\mathcal F}(y)= -(N-1)(1+\chi) {\partial P_{min} \over \partial y}$ and subsequently  leads to
\begin{eqnarray}
{\partial P_{min}\over \partial \tau} &=&  - {\partial   \over \partial y} \left(y  {\partial P_{min} \over \partial y} \right)  + \left(\alpha + \beta (N-1)(1 +\chi) -  2 \gamma y \right) \, {\partial P_{min} \over \partial y} 
\label{ex17p}
\end{eqnarray}
Differentiating the above equation with respect to $y$ and using the relation $P_{\rm sm}=  {\partial P_{min} \over \partial y}$ now gives 
\begin{eqnarray}
{\partial P_{\rm sm} \over \partial \tau} & \approx &   y \,  {\partial^2 P_{\rm sm} \over \partial y^2}   - {\partial   \over \partial y} \left( \alpha + \beta(N-1)(1+\chi) - 2 \gamma y   \right) \, P_{\rm sm} 
 \label{ex17m}
\end{eqnarray}
The above equation is analogous to eq.(\ref{ex17b}) for $P_{\rm lg}$ (except for  the constant $\mu$ now becomes $\alpha +\beta (N-1)(1+\chi)$). But, as here again $\mu \sim \beta N$ in large $N$ limit, the solution for $P_{\rm sm}(y, \tau)$ can again be given by eq.(\ref{px8}) but the constants $C_n$ are now determined from the initial condition $P_{\rm sm}(y, \tau_0)$ at $\tau=\tau_0$. 

Eq.(\ref{ex17b}) and eq.(\ref{ex17m}) give the  $\tau$-governed evolution of the probability density functions of the largest and smallest eigenvalues, respectively, of the generalized Wishart ensemble.  The main approximations used in the derivations are following:  (i)  relating $J_n$ in eq.(\ref{jn}) to $P_n$, and, ${\mathcal J}_n$ in  eq.(\ref{jnm})  to ${\mathcal P}_n(y)$ (ii) neglecting contribution of $P_{nk}(y)$  in eq.(\ref{xx18}) and ${\mathcal P}_{nk}(y)$ in eq.(\ref{xxm18}), respectively, based on the small probability of two eigenvalues simultaneously taking the extreme value $y$, (iii) validity of solution of eq.(\ref{ex18}) only near $y \sim y_c$. Notwithstanding above approximations, 
eq.(\ref{ex17}) and eq.(\ref{ex17m}) together indicate the existence of a complexity parameter formulation of the extreme eigenvalue densities for the multiparametric Wishart matrices and thereby fulfil our primary objective. Indeed the rigorous solutions of these equations are very desirable but technically very challenging and will be pursued in a separate study

\vspace{0.2in}

{\it Comparison with known results for standard Wishart ensemble:}   Previous studies   (\cite{satya1} and references therein) indicate that the extreme eigenvalue distribution for standard Wishart ensemble $S_{\infty}=C^{\dagger}\cdot C$ with $C$ as $M \times N$ matrix, with $M=N+\nu$, depends on  the ratio $c={N\over M} $. For the normalized standard Wishart matrix ${\mathcal S}_{\infty}={C^{\dagger}\cdot C\over M}$, the largest eigenvalue $x_{max}=y$ fluctuates around this edge on the scale \(N^{-2/3}\). In the asymptotic limit $M, N \to \infty$, the distribution $P_{\rm lg}(r)$ of the rescaled and recentered variable $r ={y- v \over \sigma}$, with $v, \sigma$ as constants, corresponds to Tracy Widom distribution \cite{satya1},
\begin{eqnarray}
p_{\rm lg}(r) = {1\over \sigma}  \; f_{\beta} \left(r\right).
 \label{pw}
\end{eqnarray} 
with $f_{\beta}(r)$   describing the fluctuations of the largest eigenvalue at the spectral edge for the Gaussian orthogonal ensemble (GOE, $\beta=1$) or Gaussian unitary ensemble (GUE, $\beta=2$).  Here $f_{\beta}(s)=\frac{dF_{\beta}(s)}{ds}$  with $F_{\beta}(s)$ as the cumulative density: $F_1(s)=F_2^{1/2}(s)  \, \exp\left[-\frac{1}{2}\int_s^\infty \, q(t)\,dt \right]$ and $F_2(s)= \exp\left[-\int_s^\infty (t-s) \; q^2(t)\,dt \right]$
The function $q(t)$ is the solution of the Painlevé II equation $q''(t)=t \, q(t)+2 q^3(t)$ subject to the boundary condition $q(t)\sim \operatorname{Ai}(t)$ for $x\rightarrow+\infty$. 
Further $\sigma=c^{1/6} {\langle y \rangle}^{2/3} N^{-1/3}$. 

The ratio $c$ affects the distribution of smallest eigenvalue for standard Wishart matrix too \cite{satya1}. 
For case $c < 1$, the  spectrum has a lower edge $\langle x_{min} \rangle= x_l \, N$ in the large $N$ limit.
The typical fluctuations of the smallest eigenvalue around $\langle x_{min} \rangle$ are again described by a rescaled Tracy Widom density. For $c \sim 1$ case (e.g. $M-N \ll O(N)$), however, $a \to 0$,   the lower part of the spectrum has a hard edge and  $x_{min}$ typically scales as $x_{min} \sim 1/N$ \cite{satya1, ake08}.
For the special case $M=N$ i.e $\nu=0$, the cummulative distribution of smallest eigenvalue for standard Wishart matrix is  known for all $N$ \cite{ede88, for93, for94}, $P_{min}(y) =  \frac{\Gamma(N+1)}{2^{N-1/2} \Gamma(N/2)} \int_{y}^{\infty} r^{-1/2} {\rm e}^{-N r/2} U\left(\frac{N-1}{2}, -\frac{1}{2}, \frac{r}{2} \right) \; {\rm d}r$. In the large N limit, $P_{min}$  approaches a scaling form, $P_{min} (y) \to p(yN)$ with $p(y)= {\rm e}^{-\sqrt{y}-y/2}$ (\cite{satya1} and references therein). 
The definition $P_{\rm sm} (y) = -{{\rm d}P_{min} \over {\rm d}y}$ now gives $P_{\rm sm}(y) =  \frac{\Gamma(N+1)}{2^{N-1/2} \Gamma(N/2)} y^{-1/2} {\rm e}^{-N y/2} U\left(\frac{N-1}{2}, -\frac{1}{2}, \frac{y}{2} \right)$. In the large $N$ limit and using the scaling $y=r/N$, we have ({\it supplementary material} \cite{sup})
 \begin{eqnarray}
p_{sm}(r)=\frac{1}{2} \left(1+\frac1{\sqrt{r}}\right) e^{-r/2-\sqrt{r}}
 \label{pm}
\end{eqnarray}

With eq.(\ref{ex17b}) and eq.(\ref{ex17m}) derived from eq.(\ref{pdl1}),  their steady state solutions (i.e $E=0$ solution given in eq.(\ref{fx18})) are also expected to approach  the largest and smallest  eigenvalue densities, respectively, of the standard Wishart ensemble. We thus seek whether eq.(\ref{fx18}) is consistent with eq.(\ref{pw}). Analyzing  near $y= v + \sigma r$ with $r=O(1), \sigma=O(1), v >0$, eq.(\ref{fx18})  gives $p_{\rm lg}(r)\simeq{} v^{\mu} \, e^{-2\gamma v- v^{-1}} \; \exp\left[\left(b-2\gamma v \right)r -\frac{\mu \sigma^2 r^2}{2 v^2}  +\frac{\mu \sigma^3 r^3}{3v^3}  \right]$. The latter can be approximated as 
$p_{\rm lg}(r)\simeq{} v^{\mu} e^{-2\gamma v- v^{-1}} (1+ (\mu-2\gamma v) r + O(r^2))$ for $\mu \sim 2\gamma v$ where $\mu= \alpha + \beta(N(1+\eta)-2)-2$. For $\mu \not \approx 2\gamma  a N$, ($v= a N$), the form can be approximated   by a shifted Gamma distribution over its central region, $p(r)\simeq \frac{(2\gamma\sigma)^{\mu+1}}{\Gamma(\mu+1)}\left(r+\frac{aN}{\sigma}\right)^{\mu} e^{-2\gamma (\sigma r+a N)}$, (for $r> -\frac{aN}{\sigma}$). For $\mu \approx 2 \gamma N a$, the leading linear term cancels, and the function has a Gaussian profile with width \(O(\sqrt N)\), arising from the large-\(\mu\) limit of a shifted Gamma distribution. Thus eq.(\ref{fx18}) at best  is consistent with  \(f_1(s)\) near the peak, but does not  exact represent \(f_1(s)\). The root cause  of the deviation from the previous results lies in eq.(\ref{ex18}) which requires a detailed technical analysis and will be pursued separately in a future study.

\section{Diffusion of the Principal Component}

As mentioned in section II.C, the standard principal component measure  $\langle r_i \rangle$ is defined in terms of the ordered spectral {\it jpdf}. Here we consider $\langle x_i \rangle= \int x_i P_{ord}(X) \; {\rm D}X$ with   $\int P_{ord}(X) \; {\rm d}X =1$ and  ${\rm D}X = \prod_{n=1}^N {\rm d}x_n$. The latter along with the relation (\ref{exp1}) leads to

\begin{eqnarray}
\langle x_i \rangle &=& N! \int_{0}^{\infty} {\rm d}x_N \int_{0}^{x_{N}} {\rm d}x_{N-1} \ldots \int_{0}^{x_2} {\rm d}x_1  \; P_x(x_1, \ldots, x_N)  \label{exs1} \\
&=& N!  \int_{0}^{\infty} {\rm d}x_N    \int_{0}^{\infty} {\rm d}x_{N-1}  \ldots  \int_{0}^{\infty} \;  {\rm d}x_1 \; x_i \; O(X) \; P_x 
\label{exs2}
\end{eqnarray}
with $O(X) \equiv \prod_{k=1}^{N-1} \Theta(x_{k+1}-x_{k})$. The normalization condition on $P_x$ can now  be rewritten as $ N! \int_0^{\infty} {\rm D}X \;  P_{x} \; O(X) =1$. 

To derive $\tau$-governed evolution of $\langle x_i \rangle$, we  differentiate eq.(\ref{exs2}) with respect to $\tau$ 
(details discussed in {\it supplementary material} \cite{sup}),
\begin{eqnarray}
\frac{\partial \langle x_i \rangle}{\partial \tau}
&=&  N! \int_{0}^{\infty} {\rm D}X \;  x_i \; O(X) \; \frac{\partial P_x}{\partial \tau} 
\label{exs3}
\end{eqnarray}
with $\int_{0}^{\infty} {\rm D}X \equiv \int_{0}^{\infty} {\rm d}x_N    \int_{0}^{\infty} {\rm d}x_{N-1}  \ldots  \int_{0}^{\infty} \;  {\rm d}x_1$. 
Using eq.(\ref{pdl1})  in the right side of the above equation now gives 
\begin{eqnarray}
\frac{\partial \langle x_i \rangle}{\partial \tau} = I_1 + I_2 
\label{exs4}
\end{eqnarray}
with 
\begin{eqnarray}
I_1 &=&   N! \;  \sum_{n=1}^N \int_0^{\infty} {\rm D}X \;  x_i \, \; O(X) \, \partial_{n} \left( \sum_{m=1}^N \frac{\beta x_n}{x_m- x_n} + \beta \alpha - 2 \gamma x_i \right)  P_{x}  \\
I_2 &=&   N! \;  \sum_{n=1}^N \int_0^{\infty} {\rm D}X \; x_i \,  O(X) \;  \partial_n^2 ( x_n  P_{x})  
\label{exs5}
\end{eqnarray}
Using partial integration, $I_1$ and $I_2$ can further be reduced as 
\begin{eqnarray}
I_1 &=&  -   N! \;  \sum_n \int_0^{\infty} {\rm D}X \; \left( O \, \delta_{in} + x_i \,  {\partial_n O} \right) \; \left( \sum_{m=1}^N \frac{\beta x_n}{x_m- x_n} + \beta \alpha - 2 \gamma x_n \right)  P_{x}, \\
I_2 &=&  N! \;  \sum_{n=1}^N \int_0^{\infty} {\rm D}X \; x_i \, \left(x_n  \,  {\partial_n^2 O} + 2 \, \delta_{in} \, {\partial_n O} \right) \, P_{x}, 
\label{exs6}
\end{eqnarray}
with $ {\partial_n^m} O \equiv  \frac{\partial^m  O}{\partial x_n^m}$. Differentiating $O(X)$ gives 
\begin{eqnarray}
{\partial_n} O  &=& O_{n-1} \, \delta(x_n -x_{n-1}) -O_{n} \, \delta(x_{n+1} -x_{n}), \\
{\partial^2_n} O  &=& O_{n-1} \, \partial_n \delta(x_n -x_{n-1}) -O_{n} \, \partial_n \delta(x_{n+1} -x_{n}) - 2 \; O_{n,n-1}  \delta(x_n -x_{n-1})  \delta(x_{n+1} -x_n)
\label{exs7}
\end{eqnarray}
where $O_n(X) \equiv \prod_{k=1, \not=n}^{N-1} \Theta(x_{k+1}-x_{k})$ and 
 $O_{n,n-1}(X) \equiv \prod_{k=1, \not=n, n-1}^{N-1} \Theta(x_{k+1}-x_{k})$
. Using  eq.(\ref{exs1}) along with the normalization condition on $P_x$, $I_1$ can be rewritten as

\begin{eqnarray}
I_1 &=& 2 \gamma \langle x_i \rangle  - \beta \alpha  - (J_{1} + J_{2})
\label{exs8}
\end{eqnarray}
where 
\begin{eqnarray}
J_{1} &=&  N! \;  \sum_n \int_0^{\infty} {\rm D}X \;   \left(x_i \; O_{n-1} \, \delta(x_n -x_{n-1}) - x_i \; O_{n} \, \delta(x_{n+1} -x_{n})\right) \; \left( \beta \alpha - 2 \gamma x_n  \right)  P_{x}, \label{j1} \\
J_{2} &=&   N! \;  \sum_n \int_0^{\infty} {\rm D}X \;   \left(O \; \delta_{in}  + x_i \; O_{n-1} \, \delta(x_n -x_{n-1}) - x_i \; O_{n} \, \delta(x_{n+1} -x_{n})\right) \; F(x_n) \,  P_{x}, 
\label{j2}
\end{eqnarray}
with $F(x_n)  \equiv \sum_{m=1, \not=n}^N \frac{x_n}{x_m- x_n}$. To proceed further, we define the average of ordered variable $x_i$ over the reduced spectral space consisting of $N-1$ variables $x_k$ with $k \not=n$, 
\begin{eqnarray} 
 \langle x_i \rangle_{c} =  N! \;  \int_{0}^{\infty} {\rm d}x_N \int_{0}^{x_{N}} {\rm d}x_{N-1} \ldots \int_{0}^{x_{n-1}} {\rm d}x_{n-2}  \int_{0}^{x_{n+1}} {\rm d}x_{n-1} \int_{0}^{x_{n+2}} {\rm d}x_{n+1} \ldots \int_{0}^{x_2} {\rm d}x_1 \,  x_i  \, P_{xc}
\label{xc}
\end{eqnarray}
Here $P_{xc}$ refers to $P_x$ with $x_n = x_{n-1}$ and it describes a distribution of $N-1$ variables $x_1, x_2, \ldots, x_{n-1}, x_{n+1}, \ldots, x_N$ only (with $x_n$ not included). Using the above definition, $J_1$ can be rewritten as \cite{sup}
\begin{eqnarray}
J_{1} &=& -\left( \beta \alpha \langle x_{i-1} \rangle_{c} - 2 \gamma \langle x_{i-1}^2 \rangle_{c} + \beta \alpha \langle x_{i+1} \rangle_{c} - 2 \gamma \langle x_{i+1}^2 \rangle_{c} \right) + \nonumber \\
& & \sum_{n=1,\not=i}^N \left( \beta \alpha  \langle x_i \rangle_{c} - 2 \, \gamma  \langle x_i x_{n-1} \rangle_{c} +  \beta \alpha  \langle r_i \rangle_{c} - 2 \, \gamma  \langle x_i x_{n+1} \rangle_{c}  \right),
\label{jj1}
\end{eqnarray}

Expanding eq.(\ref{j2}) for $J_2$, we have
\begin{eqnarray}
J_{2} &=&     N! \;  \int_0^{\infty} {\rm D}X \;  O \; F(x_i)  P_{x} 
 + \sum_n \int_0^{\infty} {\rm D}X \; x_i \left( O_{n-1} \, F(x_{n-1})-  O_{n} \, F(x_{n+1})\right) \;  P_{x}
\label{j22}
\end{eqnarray}

To evaluate $J_2$, we note that the maximum contribution to the integral containing the term $F(x_n)$ comes from the eigenvalues closest to $x_n$ i.e $x_{n-1}$ and $x_{n+1}$.  A first order approximation then gives $F(x_n)   \approx  \frac{x_n}{|x_{n+1}- x_n|}  - \frac{x_n}{|x_{n}- x_{n-1}|}$. As both $|x_{n+1}- x_n|$ and $|x_{n}- x_{n-1}|$ are statistically of the same order, the contribution from $J_2$ is expected to be negligible as compared to other terms. Substitution of eq.(\ref{jj1}), eq.(\ref{j22}) in eq.(\ref{exs8}) along with $J_2 \sim 0$, gives 
\begin{eqnarray}
I_1 &=& 2 \gamma \langle x_i \rangle  - \beta \alpha  -\left( \beta \alpha \langle x_{i-1} \rangle_{c} - 2 \gamma \langle x_{i-1}^2 \rangle_{c} + \beta \alpha \langle x_{i+1} \rangle_{c} - 2 \gamma \langle x_{i+1}^2 \rangle_{c} \right) + \nonumber \\
& & \sum_{n=1,\not=i}^N \left( \beta \alpha  \langle x_i \rangle_{c} - 2 \, \gamma  \langle x_i x_{n-1} \rangle_{c} +  \beta \alpha  \langle x_i \rangle_{c} - 2 \, \gamma  \langle x_i x_{n+1} \rangle_{c}  \right),
\label{ii1}
\end{eqnarray}

\begin{eqnarray}
I_1 &=& 2 \gamma \left( \langle x_i \rangle + \langle x_{i-1}^2 \rangle_{c} + \langle x_{i+1}^2 \rangle_{c} \right) 
- \beta \alpha \left(1  +  \langle x_{i-1} \rangle_{c}  + \langle x_{i+1} \rangle_{c} \rangle - 2(N-1)  \langle x_i \rangle_{c} \right) + \nonumber \\
& - 2 & \sum_{n=1,\not=i}^N \left( \gamma  \langle x_i x_{n-1} \rangle_{c} +  \, \gamma  \langle x_i x_{n+1} \rangle_{c}  \right),
\label{ii1}
\end{eqnarray}

 From eq.(\ref{exs6}), $I_2$ can be rewritten as 
\begin{eqnarray}
I_2 &=& 2 \, \langle x_{i-1} \rangle_{c}  - 2 \, \langle x_{i+1} \rangle_{c} ) -2 \sum_{n=1}^N  \langle x_i \, x_{n+1} \rangle_{cc}  
\label{ii2} 
\end{eqnarray}
where the symbol  $\langle x_i \rangle_{cc}$ in eq.(\ref{ii2}) refers to averaging over reduced space not including $x_n$ as well as $x_{n+1}$. 

Substitution of $I_1$ from eq.{\ref{ii1}) and $I_2$ from eq.(\ref{ii2}) in eq.(\ref{exs6}), we have 
\begin{eqnarray}
\frac{\partial \langle x_i \rangle}{\partial \tau} &=& 
 2 \, \left( \gamma \langle x_i \rangle  +  \langle x_{i-1} \rangle_{c}  - \langle x_{i+1} \rangle_{c} \right)+ 2 \gamma \left( \langle x_{i-1}^2 \rangle_{c} + \langle x_{i+1}^2 \rangle_{c} \right) 
- \beta \alpha \left(1  +  \langle x_{i-1} \rangle_{c}  + \langle x_{i+1} \rangle_{c} - 2(N-1)  \langle x_i \rangle_{c} \right) + \nonumber \\
& - 2 & \sum_{n=1,\not=i}^N \left( \gamma  \langle x_i x_{n-1} \rangle_{c} +  \, \gamma  \langle x_i x_{n+1} \rangle_{c}  +   \langle x_i \, x_{n+1} \rangle_{cc}  \right).
\label{exsf}
\end{eqnarray}
The above equation, describing $\tau$-governed evolution of the ordered eigenvalue $\langle x_i \rangle$, is a hierarchical relation involving ordered averages over reduced spectral spaces. While an exact solution of the above equation is technically difficult, it exists in principle and thereby supports our main claim, namely, the evolution of all spectral measures can be described  by the complexity parameter formulation.

\section{Conclusion}

In the end, we summarize our main results and open questions. 
We find  while the generalized Wishart process are driven by many ensemble parameters, a transformation from original ensemble parameter space to the complexity space  reduces  them to  a single collective parameter driven standard Wishart process.  The reduction not only  simplifies spectral analysis, it also reveals a great deal of hidden universality underneath  generalized Wishart processes, and thereby uncovers invariant macroscopic behaviors across seemingly unrelated physical and mathematical systems.

Starting from a statistically analogous initial condition, different Wishart processes  (those involving different functional forms of the variances and mean values) share the same complexity constants and evolve along the same path in complexity space. Two such processes are expected to share analogous spectral density behavior if both occur at same point of the path at some stage of evolution; the analogy however need not survive after or before this point. Different initial conditions  imply the processes to occur in general along different paths which do not cross each other. This is because the change in initial conditions only change the complexity constants, leaving the form of the ensemble complexity parameter unaffected. This is however not applicable to  two different types of ensembles; as indicated in the text, the latter's form depends on the ensemble constraints e.g correlated or uncorrelated.

The complexity space formulation of the generalized Wishart processes described above is not merely a convenient mathematical reparameterization, it projects the complicated high-dimensional parameter space  onto a one-dimensional complexity manifold. As the ensemble parameters themselves are functions of the physical/system parameters, this implies  many apparently independent physical controls collapse, at the level of spectral statistics, onto a single effective coordinate/ control (in terms of the rescaled complexity parameter $\Lambda_x$). Different physical systems can therefore have completely different microscopic parameters but identical spectral statistics if they have the same spectral complexity parameter and subjected to same matrix constraints.

The $\Lambda$ formulation suggests a  complexity-based phase diagram i.e replacing conventional multidimensional phase diagrams by a one-dimensional complexity diagram. Assuming the system parameters set as ${\mathcal S} \equiv (s_1,s_2,s_3,\ldots) $, a relevant query is how spectral correlations change throughout this parameter space. The $\Lambda$ formulation implies that many points in the space ${\mathcal S}$ can be grouped into equivalence classes e.g. $ (s_1, s_2,\ldots) \sim (s'_1, s'_2,\ldots) $ if $ \Lambda(s_1,s_2,\ldots)= \Lambda(s'_1,s'_2,\ldots)$. The physically relevant diagram then becomes $\text{spectral regime}\quad\longleftrightarrow\quad\Lambda$. For example, a weakly correlated / simple regime for $ \Lambda \ll1$, a crossover regime for $ \Lambda \sim1$, a strongly correlated / complex regime for $ \Lambda \gg1$ (with precise interpretation dependent on the ensemble of interest).

 The complexity parameter formulation has many implications in context of realistic applications too. Indeed 
 the basic idea of many system parameters $\to \Lambda \to $ spectral signature makes \(\Lambda\) a potential system-level diagnostic variable e.g.  in fault detection. For example,  the eigenvalue spectrum of a covariance/correlation matrix may change when a machine starts developing a fault. Rather than monitoring huge number of eigenvalues, the  fault can be detected more  easily and efficiently by monitoring $ \Lambda$ variation with time $t$. A deviation of $ \Lambda(t)$ from its expected values $\Lambda_{\rm normal} $ could serve as an early-warning signal.

Another potential application of the parameter $\Lambda$ is as a control parameter. For example, instead of controlling multiple parameters independently to obtain a desired spectral state, say at ${\mathcal S}_t \equiv (s_{1t}, s_{2t}, s_{3t},\ldots) $, it is more efficient to control $ \Lambda=\Lambda({\mathcal S}) $ to reach the target $\Lambda_{\rm target} ({\mathcal S}_t)$. Indeed the desired spectral state  may be produced by many combinations of physical parameters; this  can then  be used as a kind of complexity-based control protocol. The information is particularly useful for Wishart processes, latter appearing in many domains of current interest e.g. reduced density matrices, covariance matrices, random quantum states, entanglement spectra, and statistical descriptions of noisy quantum systems. For example,  in quantum infomation studies,  $\Lambda$ as a parameter governing the Schmidt eigenvalues makes it a common parameter controlling several information-theoretic quantities e.g. Renyi entropies, Von-Neumann entropy of reduced density matrices, distribution of extreme Schmidt eigenvalue etc.

In quantum chaos, the changing complexity of the Hamiltonian due to an increasing interaction or decreasing integrability is expected to manifest througn an increase in  \(\Lambda\). The latter can then be used  as a quantitative measure of the progression $ \text{integrable} \rightarrow \text{crossover} \rightarrow \text{chaotic}$. This has clear advantage over simply labeling a system "chaotic": \(\Lambda\) would potentially quantify how far the system has moved into the chaotic regime.

In quantum many-body systems, If $ \Lambda=\Lambda(E,W,J,h,\ldots), $ where \(E\), disorder \(W\), interaction \(J\), field \(h\), etc. characterize the system, the spectral statistics can be represented as $ \mathcal P_{\rm spectral} = \mathcal P_{\rm spectral}(\Lambda)$. As discussed in  \cite{pflat}, this indeed leads to a unified description of crossovers between different dynamical regimes. This reveals that the spectral correlations are driven by a single complexity coordinate instead of  independent changes in disorder, interaction, energy, and system size. Indeed different combinations of system parameters e.g. disorder strength, energy, dimensionality, correlations, etc. leading to  same \(\Lambda\),  can be characterized as a spectral universality class using $ \Lambda $. Thus \(\Lambda\) provides a way of defining a universality class of physical systems:
$ \text{same }\Lambda \quad\Rightarrow\quad \text{same spectral statistical class}.$ This could potentially be used for comparisons between systems that look microscopically unrelated \cite{pflat}.

For communication networks, financial networks, power grids, sensor networks, etc., covariance matrices are routinely constructed from high-dimensional measurements and related eigenvalue spectrum can become complicated. The possibility of reducing the spectral information to $ \Lambda$ implies $ \text{high-dimensional data} \rightarrow \text{Wishart matrix} \rightarrow \text{spectrum} \rightarrow \Lambda.$ This is useful because \(\Lambda\) could be much easier and more efficient to track rather than the entire spectrum.

In manufacturing, many physical variables e.g. temperature $ T$, pressure $P$,  density $\rho$ etc. can fluctuate simultaneously, thereby affecting the correlation/covariance structure of measured data. With  resulting Wishart spectral statistics governed by $\Lambda$,  a variation of $ \Lambda$ with time could potentially be used as a single process-health indicator of the manufacturing  process.

The parameter $\Lambda$ can potentially be used as an experimentally measurable "complexity coordinate". For example,  due to difficulty involved in their measurement, all the microscopic parameters  $s_i$ for a system  may not be known during an experiment. The experimenter can however measure a host of spectral properties e.g. ensemble averaged spectral density, spacing distribution, number variance etc., use them to infer $Lambda$ and thereby for the characterization of the system. Instead of the description that  "the system has  parameters $s_1,s_2,\ldots s_n$", it is sufficient to state that "the system is at complexity $\Lambda$." This could be particularly useful when the microscopic description is inaccessible.

While the route  from the set  $(s_1, \ldots, s_n) \to \Lambda \to$  {\it spectral  universality class} is relevant, experimentally one often faces a reverse situation e.g. to extract information about the underlying system from a  specific spectrum. By identifying its universality class, we can associate a $\Lambda$-parameter, say $\Lambda_{measured}$ to the spectrum. The spectral measurement now constrains the allowed possibilities  of the physical parameters through $\Lambda(s_1, \ldots, s_n)=\Lambda_{measured}$. Although this does not generally determine all $s_i$'s uniquely—the inverse problem is underdetermined—but it identifies a valuable manifold of physically equivalent parameter combinations.

The above describes only a few applications of $\Lambda$ formulation. Indeed the latter has applications to a wide range of dynamical processes occurring in  complex systems that can be described by a linear operator, represented by a generalized random matrix ensemble (\cite{pflat, pvalla}).

The current study focuses only on the theoretical formulation of the ensemble averaged spectral density as well as extreme eigenvalue distribution  during the dynamical process. It is also important to analyze the spectral fluctuations  as well as eigenfunction statistics of the generalized Wishart processes. With  detailed information for these measures  available for  standard Wishart process \cite{pslg, sp}, the mapping described in present work can directly be used to gain the desired information. We are currently pursuing this analysis and hope to report the results in near future. Another important but so far unanswered question is about the non-Gaussian covariance matrix ensembles.

The mapping into an effective parameter domain referred above as complexity space is not confined only to generalized Wishart processes (positive definite Hermitian process) and has been derived for other matrix-valued stochastic processes e.g. Hermitian (unconstrained) as well as non-Hermitian processes \cite{pvalla, ptche, psgs1, psrd1} . The extension  to non-Gaussian positive definite Hermitian processes is however  still an open question.  Indeed a detailed information about the non-Gaussian constrianed processes  is very desirable: although the covariance matrices appearing in complex systems are often Gaussian randomized (based on central limit theorem) and their parametric variation is a GWP, this need not always be the case.

The complexity space is in general a unique parameter space associated with a system described by a generalized multiparametric ensemble:  its coordinates  contain information about underlying symmetry constraints as well as conservation laws of the system (the one represented by the ensemble) and also mark the path along which the process occurs. 
It  provides therefore a unified framework for connecting systems with very different microscopic structures but subjected to same global constraints (e.g. symmetries and conservation laws) and more detailed, in-depth analysis, including numerical as well as experimental components is very much desirable.  Another very important but not yet properly analyzed query  is the connection of  complexity parameter to time $t$. Indeed as the variation of a system parameter for a given system occurs in time, and the complexity parameter $\tau$ contains collective information about all system parameters, an implict connection between $\tau$ and $t$ is very much expected. A detailed analysis of  the connection of complexity space to system parameter space and thereby time is thus also needed.

\acknowledgments

Pragya Shukla is grateful to Anusandhan National Research Foundation(ANRF), India for
 the financial support provided for the research under Matrics grant
scheme (FILE NO. ANRF/ARGM/2025/000587/TS).

\end{document}